\documentclass[aps,prb,reprint,groupedaddress,longbibliography]{revtex4-2}

\usepackage[T1]{fontenc}
\usepackage{lmodern}
\usepackage{amsmath,amssymb,mathtools}
\usepackage{graphicx,booktabs,microtype}
\usepackage{xcolor,hyperref}
\colorlet{DPrevision}{black}
\colorlet{DPcollision}{black}
\hypersetup{colorlinks=true,linkcolor=blue!45!black,
  citecolor=blue!45!black,urlcolor=blue!45!black,
  pdftitle={Long-range non-Markovianity despite finite Markov length and its detection using the birthday paradox}}

\newcommand{\be}{\begin{equation}}
\newcommand{\ee}{\end{equation}}
\newcommand{\bea}{\begin{eqnarray}}
\newcommand{\eea}{\end{eqnarray}}

\renewcommand{\i}{\text{i}}

\begin{document}

\title{Long-range non-Markovianity despite finite Markov length \\ and   its detection using the birthday paradox}
\author{Tarun Grover}
\affiliation{Department of Physics, University of California at San Diego,
La Jolla, California 92093, USA}

\begin{abstract}
\noindent
Local classical Gibbs states are spatially Markovian, and one typically regards long-range conditional mutual information (CMI) as a telltale signature of non-Markovianity. Here we show that well-known nonequilibrium systems can have distinctive non-Markovian features despite short-range CMI. To expose these features, we introduce two measures of non-Markovianity that can be estimated directly from experimental snapshots. Given regions $A$ and $C$, and an intervening buffer $B$, the ``Markov witness'' is the normalized sum over $b$ of the difference between the two sides of the Markov condition $P(a,b,c)P(b)=P(a,b)P(b,c)$. Since this measure is built using collision probabilities, unlike CMI, it benefits from the square-root sampling advantage of the birthday paradox. To avoid cancellations, we also define the ``Markov defect'' by taking the absolute difference before summing over $b$.  We show that if either measure is long-ranged, so is the effective
Hamiltonian $-\log P$, and this can occur even when CMI decays exponentially. We demonstrate this possibility in an exactly solvable model. This phenomenon occurs also in 1d directed percolation (DP), where we show analytically that throughout a finite interval immediately below the absorbing transition, the witness and
defect remain nonzero at large distances, with the entire signal coming from collisions in which all sites in $B$ are inactive! We find numerical evidence that this interval extends down to a ``collision transition'' \textit{within} the active phase. Finally, we numerically study these correlators in Toom's cellular automaton,  and use field theory to argue that cancellations  suppress the witness relative to the defect.

\end{abstract}

\maketitle

{\footnotesize
\hypersetup{linktoc=all,linkcolor=black}
\tableofcontents}

\section{Introduction}
A familiar way to detect a continuous phase transition is via correlation functions of local operators~\cite{Anderson_book,wen2007quantum}. For example, at the ferromagnetic transition in the
Ising model, the correlation length obtained from spin-spin correlations diverges. Interestingly, in systems far from equilibrium, one can encounter phase transitions across which all ordinary local correlation functions remain analytic. A paradigmatic example is the toric code subjected to decoherence~\cite{dennis2002,bao2023mixed,fan2023diagnostics,lee2023quantum}. Remarkably, at this very transition the length scale associated with the decay of conditional mutual
information (CMI) diverges~\cite{sang2025stability}. CMI captures spatial non-Markovianity, i.e., correlations between spatially separated regions that are not mediated by the intervening degrees of freedom. CMI has also proven useful in characterizing nonequilibrium physics in classical many-body systems~\cite{lloyd2025diverging,chen_grover_dp,chen_grover_rg,chen_grover_cutoff,gopalakrishnan2026thermodynamic}. The goal of this paper is to introduce and explore information theoretic measures of conditional correlations for classical distributions that, like CMI, vanish for spatially Markovian distributions but can be considerably easier to estimate using experimental or Monte Carlo snapshots. Using a combination of analytical results and Monte Carlo numerics applied to a range of stochastic cellular automata, we will show that these measures can expose non-Markovian physics, such as long-range interactions in the effective Hamiltonian, that CMI can miss. We also obtain exact results for these measures in 1d directed percolation (DP).

Let us now recall a few reasons one may want to study conditional correlations in many-body systems. Firstly, Gibbs states of local classical Hamiltonians are spatially Markovian: if one divides the whole system into three regions $A$, $B$, and $C$ such that $A$ and $C$ are separated by a distance greater than the range of interactions, then once the degrees of freedom in region $B$ are specified, the configurations in $A$ and $C$ are mutually independent~\cite{clifford1971markov}. This spatial Markov property holds at all temperatures, including a finite-temperature critical point where the correlation length diverges. A simple way to state this property is that the CMI $I(A:C|B)$ vanishes. Recent developments show that Gibbs states of local quantum Hamiltonians are approximately Markovian in the sense that the CMI decays exponentially with the distance between $A$ and $C$~\cite{chen_rouze,nishikawa2026global2d,nishikawa2026thermal,kim2026global}. The corresponding length scale is called the Markov length. From this perspective, long-range CMI (i.e., CMI that, at long distances, decays either as a power law or does not decay at all) provides a powerful tool to certify non-Gibbs states. In fact, part of our motivation is the converse question: are there systems where the underlying distribution admits no local Gibbs description despite an exponential decay of CMI, and if such systems do exist, how does one detect them?

One might wonder whether non-local Gibbs states require long-range interactions in the underlying dynamics. However, such states can arise naturally even when the dynamics is local in space-time. A few well-known examples are the critical point of the dephased toric code~\cite{sang2025stability}, the strong-to-weak symmetry breaking phase for Ising spins subjected to local decoherence~\cite{lee2023quantum,lessa2024strong,chen_grover_rg}, and the critical steady state of one-dimensional DP~\cite{chen_grover_dp}.

Spatial Markovianity also plays a central role in defining mixed-state phases of matter~\cite{coser2019classification,rakovszky2024defining,sang2024mixed,sang2025stability,sang_local}: if a density matrix can be evolved into another density matrix in a short time under local dynamics while keeping CMI short-ranged, then the process can be approximately undone, thereby giving a reasonable definition of when two states can be considered as belonging to the same phase of matter~\cite{sang2025stability,sang_local}. Relatedly, there exist exotic transitions at which these conditional correlations become singular in $O(1)$ time~\cite{bao2023mixed,fan2023diagnostics,lee2023quantum,lessa2024strong,chen2023separability}, and there is growing interest in realizing such transitions experimentally~\cite{zhang2025probing,wang2026observation,wei2026strong}. Furthermore, the behavior of CMI at different scales can also constrain renormalization group flows between nonequilibrium fixed points~\cite{chen_grover_rg}.

The same idea of local reversibility has recently been used to define ``phases of data'' in the context of diffusion models~\cite{hu2025local}. Relatedly, conditional correlations can
constrain the efficacy of learning in various machine learning architectures~\cite{kumar2026unlearnable,cagnetta2026deriving}. For instance, in language models, the additional
information that the beginning of a sentence provides about the next word, given the intervening words, is precisely a CMI.

For all these reasons, we would like to be able to measure conditional correlations directly from experimental or Monte Carlo snapshots, without any knowledge of the underlying microscopic dynamics. Here we will focus exclusively on classical probability distributions. Unfortunately, estimating the Shannon entropies entering CMI from snapshots alone can require nearly as many samples as there are accessible configurations of $ABC$. Further, as we will soon see, CMI can miss salient aspects of conditional correlations: it can decay exponentially with distance even when conditional correlations for certain configurations of $B$ remain nonzero at arbitrarily large distances, and relatedly, the effective Hamiltonian associated with the underlying distribution is non-local (this will be made precise below). 

Motivated by these observations, we consider the possibility of exploiting the ``birthday paradox'' to capture conditional correlations: although there are 365 possible birthdays, the probability that at least two people share a birthday exceeds 50\% in a group of just 23 people (or, if each of us submits ten papers to the arXiv every year, a group of just three of us suffices to have a greater than 50\% chance of sharing a submission date!). This happens because the number of pairs grows quadratically with the number of people. This feature is common to calculations of collision probabilities and we will therefore seek measures of conditional correlations that potentially can be formulated in terms of collision probabilities.

Let's recall that for a classical probability distribution $P$, CMI is given by
\begin{eqnarray}
 I(A:C\mid B) & = & S(AB) + S(BC) - S(B) - S(ABC) \nonumber \\
& = & \sum_{a,b,c}P(a,b,c)
 \log\frac{P(a,b,c)P(b)}{P(a,b)P(b,c)},
 \label{eq:shannon}
\end{eqnarray}
where $S(X) = - \sum_{x} P(x) \log P(x)$ denotes the Shannon entropy of the marginal distribution $P(x)$, with $x$ labeling the configurations in region $X$. In the worst case, estimating a Shannon entropy $S(X)$ requires order $K/\log K$ samples at fixed additive accuracy~\cite{jiao_entropy}, where $K$ is the size of the configuration space of $X$. Estimating CMI through these entropies therefore requires a number of samples comparable to the number of accessible configurations of $ABC$, up to logarithmic factors.

Eq.~\eqref{eq:shannon} implies that the CMI vanishes when the Markov condition
\begin{equation}
P(a,b)P(b,c)=P(a,b,c)P(b),
\label{eq:markov}
\end{equation}
is satisfied for every $a,b,c$. Our main observation is that both sides, when summed over $b$, are collision probabilities. One can then define an object of the form $I_{\textrm{witness}} \propto \sum_b \left(P(a,b,c)P(b) - P(a,b)P(b,c)\right)$ for fixed $a,c$ that vanishes identically for Markovian distributions, and therefore serves as a `witness' for non-Markovianity. Owing to the birthday paradox, the number of samples needed to estimate these collision probabilities will typically scale as the square root of the number of accessible configurations~\cite{acharya_renyi,skorski_collision}. Of course, even when $P(a,b)P(b,c) \neq P(a,b,c)P(b)$, $I_{\textrm{witness}}$ can be small or even vanish due to cancellations. We therefore also introduce a `Markov defect' based on $\sum_b |P(a,b,c)P(b) - P(a,b)P(b,c)|$ for fixed $a,c$. Whether the Markov defect is also easier to estimate than CMI depends on the underlying probability distribution. However, as we will see in Sec.~\ref{sec:renewal}, the defect is of considerable conceptual interest in its own right.

A more familiar quantity that also benefits from the birthday paradox is the second R\'enyi CMI $I_2$, obtained by replacing the Shannon entropies in Eq.~\eqref{eq:shannon} by $S_2(X)=-\log P_2(X)$, where $P_2(X)=\sum_x P(x)^2$. However, unlike the Markov witness and defect, $I_2$ is generically nonzero even for local Gibbs states and therefore is not a good measure of non-Markovianity.

One of our main results is that if either the Markov witness or the Markov defect is long-ranged, so are the interactions in the effective Hamiltonian $-\log P$. Interestingly, this can happen even when the Markov length is finite. This may seem surprising since, in one dimension, any
translation-invariant distribution $P$ with a finite Markov
length admits a local Gibbs approximation with arbitrarily small
relative entropy per spin~\cite{gray1990entropy}. We show,
however, that if either the witness or the defect is long-ranged,
the interaction strength and decay length of the approximating
Hamiltonians cannot both remain bounded as the approximation
error vanishes, even though the Markov length of $P$ remains
fixed and finite. 

To illustrate this, in Sec.~\ref{sec:renewal} we construct an exactly solvable 1d model in which both defect and witness become long-ranged across a ``collision transition'', while CMI and mutual information (MI) decay exponentially throughout. The basic observation is that a configuration of $B$ which is exponentially rare in a \emph{single} snapshot can account for a finite fraction of all \emph{pairs} of snapshots that agree in $B$. Another general result is that when $A$ and $C$ are single spins, the Markov defect is long-ranged if and only if Shannon CMI is long-ranged for the distribution proportional to $P(a,b,c)^2$.

Sec.~\ref{sec:steady-states} will be devoted to applications of the Markov witness and defect to steady states of well-known stochastic cellular automata. We will use a combination of Monte Carlo simulations and analytical arguments. For all 2d models, Monte Carlo simulations are performed in a quasi-1d geometry (multi-leg ladders). For the 2d Ising model evolved under Glauber dynamics, the witness and defect vanish in the steady state, as expected. In contrast, $I_2$ exhibits a pronounced maximum which shifts towards twice the Ising critical temperature as we increase the width of $B$.

For DP in 1d and 2d, we find numerically that close to the absorbing transition, almost the entire signal in both the witness and the defect comes from pairs of snapshots in which all sites in $B$ are inactive! Even when $B$ is completely empty, there are exponentially many possible configurations of the remaining spins, and what is being probed is the correlation between $A$ and $C$ among these configurations.

In 1d DP, we can go considerably further analytically. We show that the effective Hamiltonian $-\log P(a,b,c)$ is long-ranged \emph{throughout the active phase}, thus confirming a
conjecture of Ref.~\cite{depoorter2006stavskaya}.
Ref.~\cite{harada_kawashima2019} had numerically identified a distinct ``collision transition'' within the active phase through a singularity in the second R\'enyi entropy density and attributed it to the role of exponentially rare empty intervals. We find distinctive imprints of this transition also in our non-Markovian measures. \textcolor{DPcollision}{We analytically show that throughout a finite interval immediately below the absorbing transition at $p_c$, the witness and defect remain nonzero at arbitrarily large distances. At large even separations between $A$ and $C$, the two approach the same strictly positive value. For odd separations, we can also show that CMI decays exponentially throughout the active phase. Our numerical results suggest that the witness and defect remain long-ranged all the way down to the collision transition.} This also implies that the long-distance behavior of the Markov witness and defect need not be preserved under locally reversible channels~\cite{sang_local,chen_grover_dp}. At the collision transition as well as at the absorbing transition, we find numerical evidence for the power-law decay of the defect and the witness with nearly identical sets of exponents. Finally, we show that as $p \to  p_c$ from below, the fraction of collisions in which $B$ is empty approaches unity, even if we take the size of $B$ to infinity first.  Using the general result mentioned above relating the Markov defect to CMI, we expect that the Markov length associated with the \textit{squared distribution} $Q(a,b,c)\propto P(a,b,c)^2$ is infinite \textit{throughout} the interval between the collision and absorbing transitions. This is quite unlike the dephased toric code and its Kramers--Wannier dual~\cite{lee2023quantum,lessa2024strong,bao2023mixed,chen2023separability}, where we expect that squaring the reduced density matrix on $ABC$ simply shifts the critical point at which the Markov length diverges.

While the witness and defect nearly coincide in our Monte Carlo simulations of both 1d and 2d DP close to the absorbing transition, the situation is quite different for Toom's cellular automaton in 2d, where cancellations strongly suppress the witness relative to the defect. Building on the field-theory arguments in Ref.~\cite{chen_grover_cutoff}, we argue that both measures nevertheless decay as a cutoff-suppressed power law at the critical point.

The rest of the paper is organized as follows. In Sec.~\ref{sec:diagnostics}, we discuss the pitfalls of using R\'enyi CMI as a measure of non-Markovianity and introduce the Markov witness and the Markov defect. We discuss the solvable 1d model in Sec.~\ref{sec:renewal} and present our analytical and numerical results for various cellular automata  in Sec.~\ref{sec:steady-states}. We conclude with a brief discussion in Sec.~\ref{sec:discussion}.

\section{Collision diagnostics of non-Markovianity}
\label{sec:diagnostics}

From a conceptual perspective, CMI is the most transparent object for quantifying conditional correlations. It vanishes if and only if the underlying probability distribution is Markovian (Eq.~\eqref{eq:markov}). In one dimension, tensor network methods developed for studying nonequilibrium
systems~\cite{kemper2001transfer,blythe2007nonequilibrium,temme2010stochastic,johnson2010dynamical,harada_kawashima2019,boesl2026entanglement} have been used to estimate
CMI~\cite{lloyd2025diverging,chen_grover_dp,wang2026universal}. However, even in 1d, the cost of estimating CMI to a fixed relative accuracy can grow exponentially with the
size of the buffer region, and extending these methods even to multi-leg ladders is considerably more challenging. It is therefore natural to ask whether one might be able to efficiently estimate CMI using Monte Carlo methods. Unfortunately, estimating the Shannon entropies that enter CMI from Monte Carlo snapshots is also expensive. In the worst case, the sample complexity scales as $K/\log K$, where $K$ is the number of configurations of $ABC$ ($K=2^{|ABC|}$ for binary variables)~\cite{jiao_entropy}. 

One apparent solution to this difficulty is to exploit the aforementioned birthday paradox by instead considering the second R\'enyi CMI $I_2 = S_2(AB) + S_2(BC) - S_2(B) - S_2(ABC)$. Each of the R\'enyi entropies that enter this expression is the negative logarithm of a collision probability. Even for a nearly uniform distribution, one can estimate each of these probabilities to fixed relative accuracy with order $\sqrt K$ samples~\cite{acharya_renyi,skorski_collision}. Although both $K/\log K$ and $\sqrt{K}$ scale exponentially with the system size, the square-root reduction can substantially increase the accessible system sizes. For example, in an experiment on a finite-sized system, it does make a practical difference whether one needs $10^{14}$ snapshots or $10^7$. \emph{However}, the second R\'enyi CMI $I_2$ turns out to be a poor measure of spatial non-Markovianity because, as discussed below, it can decay algebraically even for a local Gibbs state. Recall that by the Hammersley--Clifford theorem, the Shannon CMI vanishes for such a state whenever $B$ separates $A$ from $C$ in the interaction graph.

Fortunately, one can still exploit the birthday paradox to probe spatial non-Markovianity. Below we first discuss second R\'enyi CMI and show why it can remain nonzero even in a local Gibbs state. We then construct two new measures of spatial non-Markovianity directly from the Markov condition, the ``Markov witness'' and the ``Markov defect''.

\subsection{Failure of R\'enyi CMIs as a probe of spatial non-Markovianity}
\label{sec:renyi-gibbs}

One may define the $n$th R\'enyi CMI as
\begin{equation}
 I_n(A:C\mid B)=S_n(AB)+S_n(BC)-S_n(B)-S_n(ABC),
 \label{eq:renyi-cmi}
\end{equation}
where $S_n(X)=(1-n)^{-1}\log\sum_x P(x)^n$. For integer $n>1$, the sum $\sum_x P(x)^n$ is simply the probability that $n$ independent snapshots agree in region $X$. For a nearly uniform distribution on $K$ configurations, one can estimate this probability to fixed relative accuracy with order $K^{(n-1)/n}$ samples. Thus $n=2$ gives the strongest sampling advantage, $\sqrt K$.

Let us consider a Markovian distribution, i.e., a distribution that satisfies Eq.~\eqref{eq:markov}. Using $P(a,b,c)=P(b)P(a\mid b)P(c\mid b)$ in Eq.~\eqref{eq:renyi-cmi}, we obtain
\begin{equation}
  I_n(A:C\mid B)=\frac{1}{n-1}\log\frac{\langle u_{A,n}u_{C,n}\rangle_{Q_{B,n}}}{\langle u_{A,n}\rangle_{Q_{B,n}}\langle u_{C,n}\rangle_{Q_{B,n}}},
 \label{eq:markov-renyi}
\end{equation}
where $u_{A,n}(b)=\sum_a P(a\mid b)^n$, $u_{C,n}(b)=\sum_c P(c\mid b)^n$, and the average over $b$ is taken with weights $Q_{B,n}(b)=P(b)^n/\sum_{b'}P(b')^n$. Although $A$ and $C$ are independent at fixed $b$, $u_{A,n}(b)$ and $u_{C,n}(b)$ can be correlated as we vary $b$. Thus the numerator in Eq.~\eqref{eq:markov-renyi} generically differs from the denominator. As $n\to1$, $u_{A,n}(b)=1+(n-1)\sum_a P(a\mid b)\log P(a\mid b)+O((n-1)^2)$, and similarly for $C$. The terms linear in $n-1$ are therefore identical in the numerator and denominator, so the logarithm is $O((n-1)^2)$ and $I_{n \to 1} \to0$, as expected.

As a concrete demonstration of the failure of R\'enyi CMIs as a probe of non-Markovianity, consider the Gibbs state of the nearest-neighbor ferromagnetic Ising model on the square lattice,
\begin{equation}
 P_K(\sigma)=\frac{1}{Z(K)}
 \exp\left[K\sum_{\langle ij\rangle}\sigma_i\sigma_j\right],
 \label{eq:ising-gibbs}
\end{equation}
where $\sigma_i=\pm1$ and $K>0$. We take $A$ and $C$ to be two nonadjacent sites separated by a distance $d$, with $B$ the rest of the system. A straightforward calculation gives
\begin{equation*}
 I_2=\log\frac{\langle v_Av_C\rangle_{2K}}{\langle v_A\rangle_{2K}\langle v_C\rangle_{2K}},
\end{equation*}
where $v_i=1+1/\cosh(2Kh_i)$, $h_i$ is the sum of the four spins neighboring $i$, and the averages are in the Gibbs state at coupling $2K$. Since $v_i$ is invariant under Ising spin reversal, it generically has a nonzero overlap with the energy density. Thus at $K=K_c/2$ we obtain $I_2\sim d^{-2}$~\cite{mccoy_wu}, even though $I(A:C\mid B)=0$.

\subsection{The Markov witness}
Having demonstrated that the R\'enyi CMIs don't diagnose Markovianity, we now devise a new diagnostic that builds on a simple observation. The two sides of the Markov condition, Eq.~\eqref{eq:markov}, are bilinear in the probability distribution $P$. Therefore, the difference summed over $b$ for \textit{fixed} values of $a$ and $c$, namely $\sum_b [P(a,b,c)P(b)-P(a,b)P(b,c)]$, vanishes for a Markovian distribution, and at the same time its sampling benefits from the birthday paradox, much like the sampling of the second R\'enyi entropy. Note that we \textit{do not} want to additionally sum over $a$ and/or $c$ here, because doing so results in a tautology $0 = 0$.

 For simplicity, let us take $A$ and $C$ to be single sites with Ising spins $a,c=\pm 1$. Note that for any probability distribution $P$, summing either side of Eq.~\eqref{eq:markov} over $a$ gives $P(b)P(b,c)$. Thus the difference between the two sides sums to zero over $a$, and similarly over $c$. Since each spin takes only two values, flipping either spin simply
changes the sign of the difference. We can therefore choose $a=c=1$ without losing any generality and define the ``Markov witness'' \footnote{Strictly speaking, we should call it a ``non-Markovianity witness'', but we will stick to ``Markov witness'' for brevity.},

\begin{equation}
\begin{aligned}
 &I_{\textrm{witness}}=\frac{\sum_b[P(1,b,1)P(b)-P(1,b)P(b,1)]}{\sum_bP(b)^2}\\
 &\quad=\frac{\sum_b P(b)^2[P(1,1\mid b)-P(a=1\mid b)P(c=1\mid b)]}{\sum_bP(b)^2}.
\end{aligned}
\label{eq:dcoll}
\end{equation}
Physically, the expression in square brackets in the second line is simply one fourth of the connected spin-spin correlation between $A$ and $C$ calculated using all snapshots in which $B$ has configuration $b$.

One can measure $I_{\textrm{witness}}$ by exploiting the birthday paradox as follows. With $N$ independent snapshots, we can compare all $N(N-1)/2$ pairs and select those that agree in region $B$. For a pair of snapshots with configurations $(a_1,b_1,c_1)$ and $(a_2,b_2,c_2)$, we have
\begin{align}
I_{\textrm{witness}}={}&\Pr(a_1=c_1=1\mid b_1=b_2)\nonumber\\
 &-\Pr(a_1=c_2=1\mid b_1=b_2).
 \label{eq:pair}
\end{align}
To see this, note that since the two snapshots are independent, $\Pr(a_1=c_1=1,b_1=b_2) = \sum_b P(1,b,1) P(b)$, $\Pr(a_1=c_2=1,b_1=b_2) = \sum_b P(1,b) P(b,1)$, while $\Pr(b_1=b_2)=\sum_b P(b)^2$.

In practice, we can evaluate Eq.~\eqref{eq:pair} simply by grouping snapshots according to their configuration in region $B$. Let $n_b$ denote the number of snapshots in which region $B$ has configuration $b$. Of these snapshots, let $n_{A,b}$ have $a=1$, $n_{C,b}$ have $c=1$, and $n_{AC,b}$ have $a=c=1$. For a given $b$, the number of ordered pairs of distinct snapshots satisfying $a_1=c_1=1$ is simply $n_{AC,b}(n_b-1)$, while the number satisfying $a_1=c_2=1$ is $n_{A,b}n_{C,b}-n_{AC,b}$, where we have subtracted the $n_{AC,b}$ pairs in which a snapshot is paired with itself. Taking the difference, summing over $b$, and dividing by the total number of ordered pairs of distinct snapshots that agree in $B$, we thus estimate the Markov witness as
\begin{equation}
I_{\textrm{witness}}=\frac{\sum_b\Delta_b}{Z_2},
\label{eq:counts}
\end{equation}
where $\Delta_b=n_b n_{AC,b}-n_{A,b}n_{C,b}$ and $Z_2=\sum_b n_b(n_b-1)$. A statistically significant nonzero value of $I_{\textrm{witness}}$ thus ``witnesses'' non-Markovianity. As we show in Appendix~\ref{app:samples}, $O(e^{S_2(B)/2})$ independent snapshots suffice to estimate the Markov witness to fixed additive accuracy. For $K$ equally probable configurations of $B$, this gives precisely the advertised $O(\sqrt{K})$ birthday paradox scaling.

\subsection{The Markov defect}

Since contributions from different configurations of $B$ can have either sign, $I_{\textrm{witness}}$ can vanish even for a non-Markovian distribution due to cancellations. To avoid cancellations, we can take the absolute value of the same difference that was used to define $I_{\textrm{witness}}$ before summing over $b$.  We define the ``Markov defect'' as
\begin{equation}
 \tilde{I}_{\mathrm{defect}}=\frac{\sum_b\left|P(1,b,1)P(b)-P(1,b)P(b,1)\right|}
 {\sum_bP(b)^2}.
 \label{eq:dabs}
\end{equation}
Since each term in the numerator is nonnegative, $\tilde{I}_{\mathrm{defect}}$ vanishes if and only if $P(1,b,1)P(b)-P(1,b)P(b,1)=0$ for every $b$, i.e., the distribution is Markovian. As already discussed above, choosing other values of $a,c$ gives the same answer. We use a tilde to distinguish the Markov defect defined above from its finite-sample estimator $I_{\mathrm{defect}}$ introduced below.

One may wonder if we can estimate $\tilde{I}_{\mathrm{defect}}$ in precisely the same way as $I_{\textrm{witness}}$, by simply replacing $\Delta_b$ with $|\Delta_b|$ in Eq.~\eqref{eq:counts}. However, taking the absolute value introduces a subtlety when working with finitely many snapshots. Even for a Markovian distribution, $\Delta_b$ fluctuates about zero from one set of independent snapshots to another. Taking the absolute value gives a positive background which one would like to subtract so as to detect the signal of interest. How large a background would we obtain were the underlying distribution Markovian? For a Markovian distribution, we have $P(a_1,b,c_1)P(a_2,b,c_2)=P(a_1,b,c_2)P(a_2,b,c_1)$. Thus, we can interchange the spins at $C$ between any two independent snapshots that agree in $B$ without changing their joint probability. This observation allows us to calculate the background exactly from the observed counts. Of the $n_b$ snapshots with configuration $b$ in region $B$, $n_{A,b}$ have $a=1$ and $n_{C,b}$ have $c=1$. From this we can calculate the probability that exactly $j$ snapshots have $a=c=1$ upon randomly shuffling the values of $c$. There are $\binom{n_b}{n_{C,b}}$ equally likely ways of choosing the snapshots with $c=1$. We need to choose $j$ of them from the $n_{A,b}$ snapshots with $a=1$ and the remaining $n_{C,b}-j$ from the $n_b-n_{A,b}$ snapshots with $a=-1$. Therefore,
\begin{equation}
 \Pr\nolimits_0(j\mid n_b,n_{A,b},n_{C,b})=
 \frac{\binom{n_{A,b}}{j}\binom{n_b-n_{A,b}}{n_{C,b}-j}}{\binom{n_b}{n_{C,b}}},
 \label{eq:hypergeom}
\end{equation}
where the subscript $0$ denotes the Markovian case. Since shuffling leaves $n_b$, $n_{A,b}$ and $n_{C,b}$ unchanged, we simply substitute $n_{AC,b}=j$ in $\Delta_b=n_b n_{AC,b}-n_{A,b}n_{C,b}$ and average $|\Delta_b|$ over $j$ to obtain the background
\begin{multline}
 F(n_b,n_{A,b},n_{C,b})\\
 =\sum_j |n_b j-n_{A,b}n_{C,b}|\,\Pr\nolimits_0(j\mid n_b,n_{A,b},n_{C,b}).
\end{multline}

Subtracting this background separately for each $b$, we thus estimate the Markov defect as
\begin{equation}
I_{\mathrm{defect}}=\frac{\sum_b\left[|\Delta_b|-F(n_b,n_{A,b},n_{C,b})\right]}{Z_2}.
\label{eq:excess}
\end{equation}
Thus, we compare $\sum_b|\Delta_b|/Z_2$ in the original snapshots with its average after randomly shuffling the spins in $C$ at fixed $b$. For independent snapshots drawn from a Markovian distribution, $I_{\mathrm{defect}}$ vanishes on average. For a non-Markovian distribution, the estimate of $\tilde{I}_{\mathrm{defect}}$ can still be biased at finite sample size. At fixed system size, $I_{\mathrm{defect}}$ approaches $\tilde{I}_{\mathrm{defect}}$ as the number of independent snapshots goes to infinity \footnote{Upon shuffling, the mean of $j$ is $n_{A,b}n_{C,b}/n_b$ and its standard deviation is at most of order $\sqrt{n_b}$. Thus $F$, which is $n_b$ times the mean absolute deviation of $j$ from its mean, grows at most as $n_b^{3/2}$. At fixed system size $Z_2$ grows as $N^2$, so the subtracted background divided by $Z_2$ vanishes as $N\to\infty$.}.

\textcolor{DPrevision}{Let us now estimate how many snapshots we need before we can expect to see a nonzero Markov defect.} Consider a configuration $b$ that occurs in precisely two snapshots. If either $a$ or $c$ is the same in both snapshots, $\Delta_b=0$. Otherwise, $\Delta_b=\pm1$, and interchanging the two values of $c$ merely changes its sign. In either case, $|\Delta_b|$ remains unchanged upon shuffling, and hence the contribution to the numerator of Eq.~\eqref{eq:excess} vanishes identically. We therefore need at least \textit{three} snapshots with the same configuration in $B$ to obtain a nonzero Markov defect. For $N$ independent snapshots, the expected number of such triples is $\binom{N}{3}\sum_b P(b)^3$. Setting this number equal to one gives the sample scale $N\sim\left[\sum_bP(b)^3\right]^{-1/3}
=\exp[2S_3(B)/3]$, where $S_3(B)$ is the third R\'enyi entropy of region $B$. For $K$ equally likely configurations of $B$, this gives $N\sim K^{2/3}$. \textcolor{DPrevision}{Of course, this is the scale at which we first expect to see triple collisions, and accurately estimating $\tilde I_{\mathrm{defect}}$ can require considerably more snapshots.}

  \subsection{Relation to previous works}
\label{sec:prior}

Ref.~\cite{quade1971nonparametric} introduced a quantity called the ``index of matched correlation'' which, when specialized to our setting, can be shown to be proportional to the Markov witness, although we are not aware of any applications of this index to physics.
A quantity somewhat analogous to the Markov defect was studied in Refs.~\cite{canonne_conditional,kim_discrete_ci} for testing conditional independence, where one considers the square of $P(a,c\mid b)-P(a\mid b)P(c\mid b)$ instead of its absolute value. The idea of shuffling introduced above is also closely related to permutation tests of conditional independence~\cite{kim_local_permutation,kim_discrete_ci}. Other approaches to
testing conditional independence are based directly on CMI~\cite{marx_stochastic_ci,seyfried_cmi,seyfried_conditional_lower_bounds}.  Overall, while the works cited above explore related ideas in statistics and computer science, the use of collision probabilities to probe universal aspects of spatial conditional correlations in nonequilibrium steady states remains, to our knowledge, unexplored.

\section{Long-range conditional correlations despite finite Markov length}
\label{sec:renewal}

\newtheorem{theorem}{Theorem}
\subsection{\textcolor{DPrevision}{Relation between the locality of the effective Hamiltonian and the Markov witness and defect}}

Let us first show that if either the Markov witness or the Markov defect is long-ranged, so are the interactions in the effective Hamiltonian $H(a,b,c)=-\log P(a,b,c)$. If $ABC$ is only a part of the system, $P(a,b,c)$ is the marginal obtained by tracing over the remaining spins.
{\color{DPrevision}
To be precise, we will call $H$ exponentially local if it can be written as a sum of interactions $H=\sum_X h_X$ such that for any two sites $i,j$ a distance $r$ apart~\cite{hastings_gap,manoj2026gapped},
\begin{equation}
 \sum_{X\ni i,j}\|h_X\|_\infty\le J e^{-r/\xi}, \label{eq:deflocalH}
\end{equation}
where $J,\xi>0$ are independent of the system size. Here $h_X$ is an interaction among the spins in $X$ and its operator norm $\|h_X\|_\infty$ is simply the largest value of $|h_X|$ over all configurations of these spins.

\begin{theorem}\label{thm:locality}
If $H=-\log P(a,b,c)$ is exponentially local, both $I_{\mathrm{witness}}$ and $\tilde I_{\mathrm{defect}}$ decay exponentially with the distance between the two Ising spins $A$ and $C$.
\end{theorem}

\noindent\emph{Proof.}} The basic observation is that only interactions involving \emph{both} $A$ and $C$ can make the energy cost of flipping $A$ depend on the spin at $C$. For a fixed $b$ and $c$, let $\Delta E_A(b,c)=H(1,b,c)-H(-1,b,c)$ be the cost of flipping $A$ from down to up. To relate this energy cost to the witness, \textcolor{DPrevision}{we use the chain rule to} rewrite the difference in Eq.~\eqref{eq:dcoll} as
\begin{align*}
 &P(1,1\mid b)-P(a=1\mid b)P(c=1\mid b)\\
 &\quad=P(c=1\mid b)P(c=-1\mid b)\\
 &\qquad\times\big[P(a=1\mid b,c=1)-P(a=1\mid b,c=-1)\big].
\end{align*}
Now $P(c=1\mid b)P(c=-1\mid b)\le 1/4$. Furthermore, $P(a=1\mid b,c)=1/[1+e^{\Delta E_A(b,c)}]$, and the derivative of $1/(1+e^x)$ is at most $1/4$ in magnitude.  Thus, using the mean-value theorem for any given $b$, we obtain
\begin{align}
 &\big|P(1,1\mid b)-P(a=1\mid b)P(c=1\mid b)\big|\nonumber\\
 &\qquad\le \frac{1}{16}\big|\Delta E_A(b,1)-\Delta E_A(b,-1)\big|.
 \label{eq:fixed-b-flip-bound}
\end{align}
Since the interactions in Theorem~\ref{thm:locality} are bounded, $P(a,b,c)>0$ for every configuration. We can therefore average this inequality over $b$ with weights $P(b)^2/P_2(B)$
to obtain
\begin{equation}
 |I_{\mathrm{witness}}|\le\tilde I_{\mathrm{defect}}
 \le\frac{1}{16}\max_b\big|\Delta E_A(b,1)-\Delta E_A(b,-1)\big|.
 \label{eq:flip-bound}
\end{equation}
{\color{DPrevision}
Each interaction involving both $A$ and $C$ enters the difference $\Delta E_A(b,1)-\Delta E_A(b,-1)$ four times, once for each choice of $a,c$. Thus,
\begin{equation}
 |I_{\mathrm{witness}}|\le\tilde I_{\mathrm{defect}}
 \le\frac14\sum_{X\ni A,C}\|h_X\|_\infty
 \le\frac{J}{4}e^{-r/\xi}.
 \label{eq:locality-bound}
\end{equation}

This concludes the proof. 

Part of our work is motivated by examples where CMI is short-ranged while defect and witness are long-ranged. Theorem 1 may then appear to be in  conflict with the standard result in information theory~\cite{gray1990entropy} that in one dimension, any translation invariant distribution with a finite Markov length can be approximated by a Gibbs distribution with an error in relative entropy per spin that decreases exponentially with the range of interactions (see Ref.~\cite{kato_brandao} for a quantum analogue of this result). The resolution is that while the approximating Hamiltonian can be chosen to be local at any \textit{fixed} accuracy, the constants $J$ and $\xi$ in the locality bound above may depend on the desired accuracy. Requiring both to remain bounded as the relative entropy per spin approaches zero is a strictly stronger condition. As we show in Appendix~\ref{app:local-approximation}, for a translation-invariant classical distribution on an infinite chain, this condition cannot be satisfied if either the Markov witness or the Markov defect is long-ranged.

Another way to think about it is that when CMI is short-ranged, a local approximating Hamiltonian is expected to do an excellent job of describing typical snapshots, but not all snapshots. Let's suppose that flipping $C$ changes the energy cost of flipping $A$ by an amount that remains nonzero even in the limit of large separations, but only for an exponentially rare configuration of $B$. Even this one configuration suffices to conclude that $H$ is long-ranged, since the operator norm in Eq.~\eqref{eq:deflocalH} involves a maximum over configurations.

\par}

\subsection{A collision transition despite short-range CMI in a solvable model} \label{sec:solvablemodel}

We now demonstrate via an exactly solvable model that even when CMI decays exponentially, both the Markov witness and defect can be long-ranged. The physical reason is that a configuration of $B$ which is exponentially rare in a single snapshot can account for a \textit{finite} fraction of all pairs of snapshots that agree in $B$. Theorem 1 then implies that the effective Hamiltonian is also long-ranged despite short-range CMI.

We consider an infinite chain of Ising spins and refer to the up spins as active sites. We choose the distances $d=1,2,\ldots$ between successive active sites independently with probability
\begin{equation}
 g(d)=\frac{q^d}{Z d}[2+(-1)^d],\qquad 0<q<1,
 \label{eq:renewal-gap}
\end{equation}
where $Z=-2\log(1-q)-\log(1+q)$. The origin is chosen uniformly on a very long chain to obtain a translation invariant distribution, known as a stationary renewal process~\cite{zamparo2022renewal}. The density $\rho$ of active sites is simply the inverse of the mean distance between them. The oscillatory form of $g(d)$ is motivated partly by the physics of 1d DP (Sec.~\ref{sec:dp1}) where the distances between successive active sites in the quasistationary state are
always even.

We place $A$ and $C$ at sites $0$ and $r$, with the intervening $r-1$ sites forming $B$. If there is even one active site in $B$, the spins at $A$ and $C$ are conditionally independent since we choose the successive gaps to the left and right of this site independently. Thus only the configuration in which all sites in $B$ are inactive ($\sigma_i=-1$ for every $i\in B$) contributes to CMI, the witness and the defect. For notational
convenience, we denote this configuration by $B=0$. Of course, even when $B$ is empty, the spins at $A$ and $C$ can still fluctuate, and we are interested in how strongly they are correlated among such snapshots.

A gap of length $d\ge r$ allows $d-r+1$ placements of an empty $B$. Since there are $\rho$ gaps per site,
\begin{equation}
 P(B=0)=\rho\sum_{d\ge r}(d-r+1)g(d)\sim\frac{q^r}{r}
 \label{eq:renewal-empty},
\end{equation}
i.e., $P(B=0)$ decays exponentially with $r$. Since $A$ is a single spin,
\begin{equation*}
 I(A:C\mid B)=P(B{=}0)\,I(A:C\mid B{=}0)\le P(B{=}0)\log 2.
\end{equation*}
The same argument applies to arbitrary intervals $A$ and $C$ upon replacing $\log 2$ by $\min(|A|,|C|)\log 2$. Thus the Markov length is finite for all $0<q<1$.

In contrast, the weight of this very same configuration in the witness is $P(B=0)^2/P_2(B)$. Indeed, by Eq.~\eqref{eq:dcoll} and the symmetry between $A$ and $C$,
\begin{align}
 I_{\mathrm{witness}}={}&\frac{P(B=0)^2}{P_2(B)}
 \big[P(a=c=1\mid B=0)\nonumber\\
 &\hspace{22mm}{}-P(a=1\mid B=0)^2\big],
 \label{eq:renewal-witness}
\end{align}
and $\tilde I_{\mathrm{defect}}=|I_{\mathrm{witness}}|$. If $A$ is active and $B$ is empty, the next active site must be at least a distance $r$ away, and precisely $r$ away if $C$ is also active. Thus $P(a=1,B=0)=\rho\sum_{d\ge r}g(d)$ and $P(a=c=1,B=0)=\rho\,g(r)$. Dividing by Eq.~\eqref{eq:renewal-empty} and summing the resulting series at large even $r$, we find
\begin{align*}
 &P(a=c=1\mid B=0)-P(a=1\mid B=0)^2\\
 &\hspace{15mm}\xrightarrow{r\to\infty}
 \frac{8q^2(1-q^2)^2}{(3+2q+3q^2)^2}.
\end{align*}
Thus, given that $B$ is empty, finding $A$ active makes it more likely that $C$ is active at arbitrarily large even separations, simply because $g(d)$ favors such separations.

It remains to calculate the fraction of collisions in which $B$ is empty, namely, $P(B=0)^2/P_2(B)$. Recall that $P(B=0)^2\sim q^{2r}/r^2$. To understand how this compares with the contribution from all other configurations of $B$, let us consider two snapshots that agree on a configuration with, say, three active sites in $B$. The two gaps between successive active sites must be identical in both snapshots and therefore contribute a factor $g(d_1)^2g(d_2)^2$ to the collision probability. More generally, each additional active site introduces one more gap. Let us factor out $q^{2r}$ and sum over $r$ so that we can sum over the lengths of the gaps independently. Each gap between successive active sites then contributes a factor $x=\sum_{d\geq 1}\frac{g(d)^2}{q^{2d}}=\frac{\pi^2}{2Z^2}$. Apart from a common factor from the two ends of the interval, configurations with one, two, three, $\ldots$ active sites thus contribute $1,x,x^2,\ldots$, respectively.

This leads to an interesting competition well known in the statistical mechanics of renewal processes~\cite{godreche2021condensation,giacomin2022zeros}. For $x>1$, it is favorable to have many active sites, and the fraction of collisions in which $B$ is empty decreases exponentially with $r$. For $x<1$, on the other hand, it is favorable to have only a few active sites even in an arbitrarily long interval! Consequently, one gap is typically of order $r$, giving a factor of $1/r^2$ in addition to the exponential $q^{2r}$. Thus $P_2(B)$ has the same dependence on $r$ as $P(B=0)^2$, and the empty configuration accounts for a finite fraction of collisions~\footnote{To see this at fixed $r$, suppose there are $k-1\geq 1$ active sites in $B$, dividing the distance between $A$ and $C$ into $k$ intervals. Since the two outermost gaps can extend beyond $A$ and $C$, we replace $g(d)$ for these intervals by $\sum_{j\geq d}g(j)$, which differs from $g(d)$ by at most a constant factor. After factoring out $q^{2r}$, the longest interval has weight at most of order $k^2/r^2$, since its length is at least $r/k$. Its length is fixed once we specify the remaining $k-1$ intervals. Summing over their lengths and the $k$ possible locations of the longest interval thus gives an upper bound proportional to $k^3x^{k-1}/r^2$. For $x<1$, summing over $k$ gives a finite constant times $1/r^2$, precisely the scaling of the empty configuration.}. The ``collision transition'' occurs at $x=1$, i.e., $Z=\pi/\sqrt{2}$, corresponding to $q_c^{(2)}\simeq0.7511$. For $q>q_c^{(2)}$, both factors in Eq.~\eqref{eq:renewal-witness} therefore approach nonzero constants as we increase $r$ through even integers, thus certifying that the effective
Hamiltonian $-\log P(a,b,c)$ is long-ranged \textcolor{DPrevision}{(Theorem~\ref{thm:locality})}. For instance, at $q=0.8$, an empty $B$ accounts asymptotically for $30.8\%$ of all collisions, giving $I_{\mathrm{witness}}=\tilde I_{\mathrm{defect}}\simeq0.0048$.

Notably, the effective Hamiltonian $H$ is actually long-ranged for \emph{all} $0<q<1$. Indeed, as we saw above, the conditional correlation for an
empty $B$ approaches a nonzero constant at large even separations for any $0<q<1$, and the result follows immediately from Eq.~\eqref{eq:fixed-b-flip-bound}. What changes at the
collision transition is whether this particular configuration of $B$ accounts for a finite fraction of all collisions.  It is instructive to see how these long-range interactions arise when we expand $H$ in products of Ising spins. Let us collect all terms involving both $a$ and $c$ and write their sum
as $-acJ(b)$. Clearly, flipping $C$ from down to up changes the energy cost of flipping $A$ from down to up by $-4J(b)$. Since even a single active site in $B$ makes $A$ and $C$
conditionally independent, we have $J(b)=J(0)\prod_{i\in B}\frac{1-\sigma_i}{2}$, where, as we just argued, $J(0)$ approaches a nonzero constant at large even separations. Interestingly, expanding the product gives $2^{r-1}$ interactions, \emph{each} of which is
exponentially small in $r$, with magnitude $|J(0)|/2^{r-1}$. However, when $B$ is empty, all these interactions add constructively. In fact, for any fixed $k$, there are only
polynomially many interactions involving at most $k$ spins, so that even their sum is exponentially small.

 Given that the effective Hamiltonian is long-ranged, it is also useful to ask how ordinary correlations behave in this model. Let us show that the mutual information (MI) decays
 exponentially for all $0<q<1$. Let $u(r)$ be the probability that site $r$ is active given that site $0$ is active.
Since the distance between any two active sites is the sum of one or more independently chosen gaps, introducing the generating function $G(z)=\sum_{d\geq1}g(d)z^d$, we obtain
\begin{equation*}
\sum_{r\geq1}u(r)z^r=G(z)+G(z)^2+\ldots=\frac{G(z)}{1-G(z)}.
\end{equation*}
Since $g(d)$ decays exponentially, $G(z)$ is analytic for $|z|<1/q$. Furthermore, since $g(d)>0$ for every $d$, the only solution of $G(z)=1$ for $|z|\leq1$ is $z=1$. Noting that
$G'(1)$ is simply the mean distance between successive active sites, i.e., $1/\rho$, we see that subtracting $\rho/(1-z)$ from the right hand side leaves a function analytic in a disk
of radius strictly greater than unity. Thus $u(r)-\rho$ decays exponentially with $r$, and so does the connected correlation $P(a=c=1)-P(a=1)P(c=1)=\rho[u(r)-\rho]$. For two Ising spins, MI is quadratic in this connected correlation to leading order and therefore also decays exponentially.

To summarize, in the above example $H$ is always nonlocal while MI and CMI are short-ranged, and the witness and defect are long-ranged for a range of $q$. As a variation on
Refs.~\cite{biroli2026first,biroli2023critical}, one can also construct a model in which $H$, the witness and the defect all become long-ranged as we decrease a parameter $v$ through zero. Let us start three walkers at site $1$ of a semi-infinite chain with a wall at $0$. At each step, with probability $v^2$ we reset all three to site $1$. Otherwise, each walker independently hops by $\pm1$ with probability $(1\pm v)/2$, where $-1<v<1$. If any walker hits the wall, we reset all three.  We associate an Ising spin $s(i)$ with each time step $i$, with $s(i)=1$ if either type of reset occurs at that step and $s(i)=-1$ otherwise. The distances $d$ between successive up spins are thus simply the waiting times between successive resets, whose probability distribution defines $g(d)$. We find that $-\log P$ is exponentially local for $v>0$ and long-ranged for $v\leq 0$. The witness and defect approach nonzero constants at large even separations for $v_c^{(2)}<v<0$ and decay exponentially for $v<v_c^{(2)} \simeq-0.1671$ or $v>0$. CMI and MI decay exponentially for either sign of $v$. At $v=0$ and large even $r$, $I_{\mathrm{witness}}=-\tilde I_{\mathrm{defect}}\simeq-1/(4r^2)$, CMI  $\sim 1/r^{5/2}$, and MI $\sim 1/r$. 

\subsection{\textcolor{DPrevision}{General bounds relating the Markov defect to Shannon CMI of the squared distribution}}
{\color{DPrevision}

Let us consider the distribution
\begin{equation}
 Q(a,b,c)=\frac{P(a,b,c)^2}{P_2(ABC)}\propto e^{-2H(a,b,c)}.
 \label{eq:squared-ensemble}
\end{equation}
For instance, if we keep only those pairs of independent snapshots that agree everywhere in $ABC$, their common configuration is distributed according to $Q$.

\begin{theorem}\label{thm:square}
For two Ising spins $A$ and $C$, the Markov defect of $P$ and the Shannon CMI of $Q$ satisfy
\begin{equation}
 \tilde I_{\mathrm{defect}}[P]^2\le I_Q(A:C\mid B)
 \le 8\,\tilde I_{\mathrm{defect}}[P].
 \label{eq:defect-square}
\end{equation}
Thus the Markov defect of $P$ decays exponentially if and only if the CMI of $Q$ does.
\end{theorem}

Please see Appendix~\ref{app:proof-square} for the proof.

It is worth emphasizing that the Shannon CMI of the squared distribution is quite different from the second R\'enyi CMI of the original distribution. For instance, if $P$ is a local Gibbs state, so is $Q$, and therefore both the Markov defect of $P$ and the Shannon CMI of $Q$ vanish identically. In contrast, as we saw in Sec.~\ref{sec:renyi-gibbs}, the second R\'enyi CMI of $P$ can even decay as a power law.

In our solvable model, Theorem~\ref{thm:square} gives a simple interpretation of the collision transition: as we increase $q$ through $q_c^{(2)}$, the CMI of $Q$ becomes long-ranged, while that of $P$ remains short-ranged.
\par}

\section{Collision diagnostics in equilibrium and nonequilibrium steady states}
\label{sec:steady-states}
In this section we will study several stochastic spin systems from the point of view of the measures of non-Markovianity introduced in the preceding sections. An obvious check is to
confirm that both the Markov witness and defect vanish for systems whose steady state is known to be a local Gibbs state. We will do such a test by considering the nearest-neighbor
Ising model evolved under Glauber dynamics. This will also illustrate why R\'enyi CMI is not a good measure of non-Markovianity. We will next consider three probabilistic cellular
automata whose dynamics violate detailed balance: directed percolation (DP) in 1d and 2d, and Toom's cellular automaton driven by Ising-symmetric noise. Of these, we will study 1d DP
in the most detail, since in this case we will also obtain several analytical results (see Appendix~\ref{app:dp-parity}).

\begin{figure}[htb]
 \centering
 \includegraphics[width=\columnwidth]{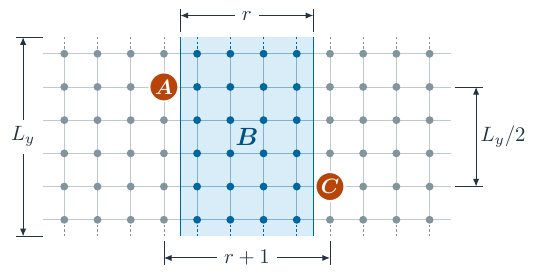}
 \caption{Geometry used for various conditional correlators in 2d. We consider multi-leg ladders with $L_x\gg L_y,r$ and periodic boundary conditions in the transverse direction.}
 \label{fig:strip-geometry}
\end{figure}

Throughout this section, we take $A$ and $C$ to be single sites. \textcolor{DPcollision}{In 1d, $B$ is the interval between them on a periodic chain of $L_x$ sites. For all three 2d models we use a cylinder of length $L_x=1024$ and circumference ${L_y=6}$, with open boundary conditions along $x$ and periodic boundary conditions along $y$.} As shown in Fig.~\ref{fig:strip-geometry}, the strip $B$ of width $r$ wraps around the cylinder, so that every path from $A$ to $C$ passes through $B$. We place $A$ and $C$ just outside opposite edges of $B$, separated by $r+1$ along the cylinder and $L_y/2$ around it, giving $d=\sqrt{(r+1)^2+(L_y/2)^2}$. Since the number of possible configurations of $B$ grows as $2^{rL_y}$, we are restricted to relatively small circumferences.
Details of the numerical simulations are provided in Appendix~\ref{app:numerics}.

\subsection{Glauber dynamics}

\begin{figure*}[t]
 \centering
 \includegraphics[width=\textwidth]{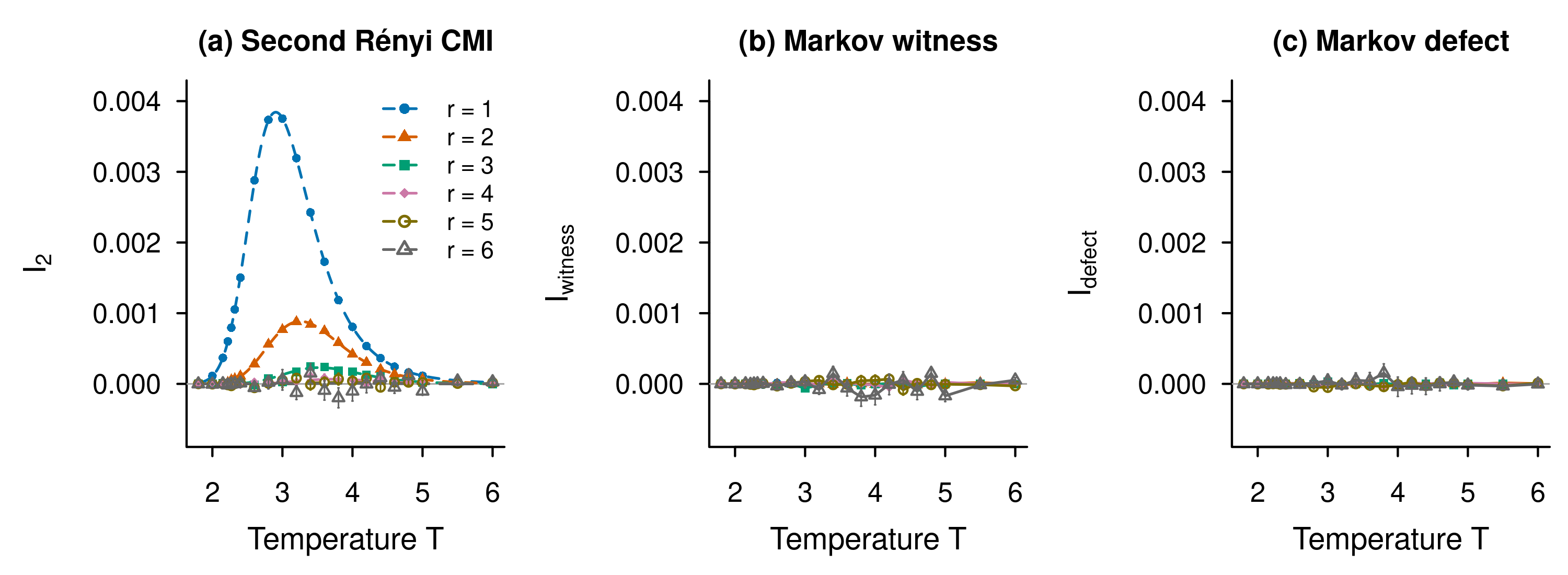}
 \caption{Various conditional correlations for the steady state of the two-dimensional Ising model under Glauber dynamics. The symbols show Monte Carlo measurements \textcolor{DPcollision}{on a $1024\times 6$ lattice} for strip widths $r=1,\ldots,6$ and the error bars denote one standard error (when the error bars are not visible, it means that the error is smaller than the symbol size). The dashed curves in (a) correspond to the exact result obtained using the transfer matrix of the Gibbs state of the Ising model on an infinitely long cylinder of circumference $L_y=6$, with no fitting parameters. Lines in (b) and (c) that join various data points are guides to the eye. See the main text and Appendix~\ref{app:numerics} for details of the Monte Carlo simulations.}
 \label{fig:glauber}
\end{figure*}

  We first consider the steady state of Glauber dynamics for the nearest-neighbor ferromagnetic Ising model on the square lattice in the absence of any magnetic field (we set $J=1$ throughout). Since Glauber dynamics satisfies detailed balance with respect to the Gibbs distribution of the Ising model, the steady state is the Gibbs state itself. Recall that for a local Gibbs state, spatial Markovianity holds even at a critical point where the ordinary correlation length diverges. It is therefore interesting to see how close to zero the Markov witness and the Markov defect are when estimated from a finite number of snapshots.

Figure~\ref{fig:glauber} shows the temperature dependence of the three measures for a cylinder of circumference $L_y=6$ and various strip widths $r$. The contrast between
the second R\'enyi CMI and the other two measures is quite clear. While both the Markov witness and the Markov defect fluctuate about zero over the entire range of temperatures
studied, $I_2$ exhibits a pronounced maximum between $T_c$ and $2T_c$, where $T_c\simeq 2.269$ is the critical temperature of the square-lattice Ising model. Interestingly, the
location of this maximum shifts towards higher temperatures as we increase the width of $B$.

 To understand the temperature dependence of $I_2$, let $m_A(b)$ denote the average magnetization at site $A$ for a given configuration $b$ in region $B$. Since $P(a\mid
b)=[1+a\,m_A(b)]/2$, we have $u_{A,2}(b)=\sum_a P(a\mid b)^2=[1+m_A(b)^2]/2$, and similarly for $C$. Substituting in Eq.~\eqref{eq:markov-renyi}, we obtain
\begin{equation}
e^{I_2}-1=\frac{\langle m_A(b)^2m_C(b)^2\rangle-\langle m_A(b)^2\rangle\langle m_C(b)^2\rangle}
{(1+\langle m_A(b)^2\rangle)(1+\langle m_C(b)^2\rangle)},
\label{eq:glauber-polarization}
\end{equation}
where the averages over $b$ are taken with weights proportional to $P(b)^2$. At low temperatures, $m_A(b)^2$ and $m_C(b)^2$ are both close to unity for typical configurations $b$,
while at high temperatures both are close to zero. Thus, in either limit, there are very small fluctuations in these quantities as we vary $b$, and one naturally expects a maximum in
$I_2$ at an intermediate temperature.

One can also understand why the location of this maximum shifts towards $2T_c$ as we increase the width $r$ of region $B$. Since the interactions are nearest neighbor,
the dependence of $m_A(b)$ on the configuration $b$ enters only through the spins in the leftmost column of $B$, and similarly for $m_C(b)$ through the rightmost column. Thus, the
numerator of Eq.~\eqref{eq:glauber-polarization} measures a connected correlation between observables defined on opposite edges of the strip. Now recall that the averages in Eq.~\eqref{eq:glauber-polarization} involve $P(b)^2$. In obtaining $P(b)$ from the Gibbs distribution, summing over the spins outside $B$ simply
introduces additional Boltzmann weights at the two edges of the strip. Squaring $P(b)$ therefore gives us an Ising model at temperature $T/2$ within the strip, with modified
interactions at its edges. One would thus expect correlations across a sufficiently wide strip to decay most slowly when $T/2=T_c$.

More explicitly, let $\Lambda_0$ and $\Lambda_1$ denote the two largest eigenvalues of the Ising transfer matrix at \textcolor{DPcollision}{inverse temperature $2/T$} in the sector even under Ising spin reversal. We are
interested in this sector since both $m_A(b)^2$ and $m_C(b)^2$ are invariant under spin reversal. For large $r$, the connected correlation in Eq.~\eqref{eq:glauber-polarization}, and
hence $I_2$, decays as $e^{-r/\xi_2}$, where $\xi_2$ can be obtained using the exact solution of the Ising model~\cite{onsager1944,kaufman1949} (see, e.g., Eq.~(2) of Ref.~\cite{bugrij_lisovyy2003}):
\begin{equation}
\frac{1}{\xi_2}=\log\frac{\Lambda_0}{\Lambda_1}
=2\operatorname{arcosh}\left(x+\frac{1}{x}-\cos\frac{\pi}{L_y}\right),
\label{eq:glauber-gap}
\end{equation}
with \textcolor{DPcollision}{$x=\sinh(4/T)$}. As anticipated, $\xi_2$ is largest when $x=1$, i.e., precisely at $T=2T_c$. Remarkably, at this temperature the second R\'enyi Markov length diverges linearly with the circumference, $\xi_2\simeq L_y/(2\pi)$ for large $L_y$, even though the Shannon CMI, and hence the R\'enyi-1 Markov length, vanishes identically.

For the circumference $L_y=6$ used in our numerics, the Ising transfer matrix is only $64\times 64$, allowing us to readily calculate $I_2$ at arbitrary $r$ on an infinitely long
cylinder. The resulting predictions, shown by dashed curves in Fig.~\ref{fig:glauber}(a), are in excellent agreement with our Monte Carlo results, with no fitting parameters. We find
that the maximum in $I_2$ occurs at $T\simeq 2.90,3.53$ and $3.97$ for $r=1,3$ and $6$, respectively.

\subsection{One-dimensional directed percolation}
\label{sec:dp1}

We now turn to directed percolation (DP) in one dimension. A simple realization of 1d DP is provided by the Stavskaya--Domany--Kinzel cellular automaton~\cite{stavskaja1968homogeneous,domany_kinzel}. We again consider Ising spins $\sigma_i=\pm1$ on each site $i$ on a periodic chain of $\textcolor{DPcollision}{L_x}$ sites. We refer to a site with $\sigma_i=+1$ as ``active'' and one with $\sigma_i=-1$ as ``inactive''. The update rule is as follows: with probability $1-p$, we set $\sigma_i(t+1)=\max\{\sigma_{i-1}(t),\sigma_{i+1}(t)\}$, while with probability $p$, we set $\sigma_i(t+1)=-1$. All sites are updated simultaneously, with independent random choices at each site and time step. Clearly, once all spins are $-1$, they remain so forever. This configuration is therefore called an ``absorbing state''. On a finite chain the system eventually reaches the absorbing state for any $p>0$, even when $p$ is close to zero. A useful quantity to study is the quasistationary (QS) distribution defined as follows. Imagine starting with all sites active and discarding at time $t$ all runs in which the system has already reached the absorbing state. The distribution of spin configurations among the remaining runs in the limit $t\to\infty$ at fixed $\textcolor{DPcollision}{L_x}$ is called the QS distribution (the order of limits is important). The most interesting aspect of this automaton is that in the thermodynamic limit, as we increase $p$, the QS distribution undergoes a phase transition at $p_c\simeq0.2945$ from a phase with a nonzero density of active sites to one in which this density vanishes. Unlike Glauber dynamics, this automaton violates detailed balance, which allows for the possibility of long-range conditional correlations.

One feature of the QS distribution is crucial for understanding our results. Suppose $\textcolor{DPcollision}{L_x}$ is even. To update the odd sites at $t=1$, we need only the spins on the even sites at $t=0$. To update the even sites at $t=2$, we in turn need only the spins on the odd sites at $t=1$, and so on. Similarly, we can update the even sites at $t=1$, the odd sites at $t=2$, etc., starting with just the odd sites at $t=0$. The two processes evolve independently since they use disjoint sets of random numbers. Let $u(t)$ be the probability that one specified process is still active at time $t$, starting with all sites active. The probability that both survive is $u(t)^2$, while the probability that at least one survives is $2u(t)-u(t)^2$. Thus, among the surviving runs the fraction in which both processes are still active is $u(t)/(2-u(t))$, which vanishes as $t\to\infty$ at fixed $\textcolor{DPcollision}{L_x}$. By symmetry, in a snapshot drawn from the QS distribution, activity is therefore confined either to the even sites or to the odd sites with equal probability. An immediate consequence is that the mutual information is long-ranged throughout the active phase (the knowledge of a particular even site being active tells us with certainty that every odd site is inactive).

\textbf{Conditional correlations in the active phase.} Let us consider the active steady state on the infinite chain, with either sublattice equally likely to survive. We choose $A$ and $C$ to be two even sites separated by a distance $r=|B|+1$. As we show in Appendix~\ref{app:dp-ends} (Theorem~\ref{thm:dp-ends}), throughout a finite interval immediately below $p_c$, the witness and defect approach the \emph{same strictly positive value} as $r\to\infty$. Remarkably, to obtain this value, it suffices to keep just $B=0$ in the numerators of Eqs.~\eqref{eq:dcoll} and~\eqref{eq:dabs}, while counting all collisions in the denominator (as in Sec.~\ref{sec:solvablemodel}, $B = 0$ denotes that all sites in $B$ are inactive).

To see what is special about an empty $B$, recall that a single active site anywhere in $B$ tells us which sublattice survives. \textcolor{DPcollision}{If, on the other hand, $B$ is empty, finding $A$ active tells us that the even sublattice survives, making it more likely that $C$ is active as well.} By Eq.~\eqref{eq:dcoll}, the contribution of an empty $B$ to the witness is
\begin{equation}
 \frac{P(B{=}0)^2}{P_2(B)}
 \left[P(a{=}c{=}1\mid B{=}0)-P(a{=}1\mid B{=}0)^2\right],
 \label{eq:empty-witness}
\end{equation}
where we have used the symmetry between $A$ and $C$. Recall that in defining the witness we could equally well have chosen $a=c=-1$. The advantage of this choice is that for an empty $B$, requiring both $A$ and $C$ to be inactive simply amounts to requiring the entire interval $ABC$ to be empty. Using $P(AB=0)=P(BC=0)$, we can thus rewrite Eq.~\eqref{eq:empty-witness} as
\begin{equation}
 \frac{P(B=0)P(ABC=0)-P(AB=0)^2}{P_2(B)}.
 \label{eq:dp-witness-intervals}
\end{equation}
Thus, apart from $P_2(B)$, we need only the probabilities of finding empty intervals of three successive lengths.

\textcolor{DPrevision}{As we show in Appendix~\ref{app:dp-empty}, throughout the active phase the probability that a long interval on the surviving sublattice is empty decreases by a factor $e^{-\sigma}$ upon adding one more site, with $\sigma>0$.} Since $A$ and $C$ are both even sites, $B$ contains one fewer even site than $AB$, and the same number of odd sites. Similarly, $ABC$ contains one more even site than $AB$, and the same number of odd sites. Since either sublattice survives with equal probability, we obtain
\begin{align*}
 P(B=0)&\simeq \frac{e^\sigma+1}{2}P(AB=0),\\
 P(ABC=0)&\simeq \frac{e^{-\sigma}+1}{2}P(AB=0).
\end{align*}
Substituting in Eq.~\eqref{eq:dp-witness-intervals}, we find that at large $r$ the contribution of the empty configuration to the witness is
\begin{equation}
 \frac{P(B=0)^2}{P_2(B)}
 \frac{e^{-\sigma}(1-e^{-\sigma})^2}{(1+e^{-\sigma})^2}.
 \label{eq:dp-witness-active}
\end{equation}

\begin{figure*}[t]
 \centering
 \includegraphics[width=\textwidth]{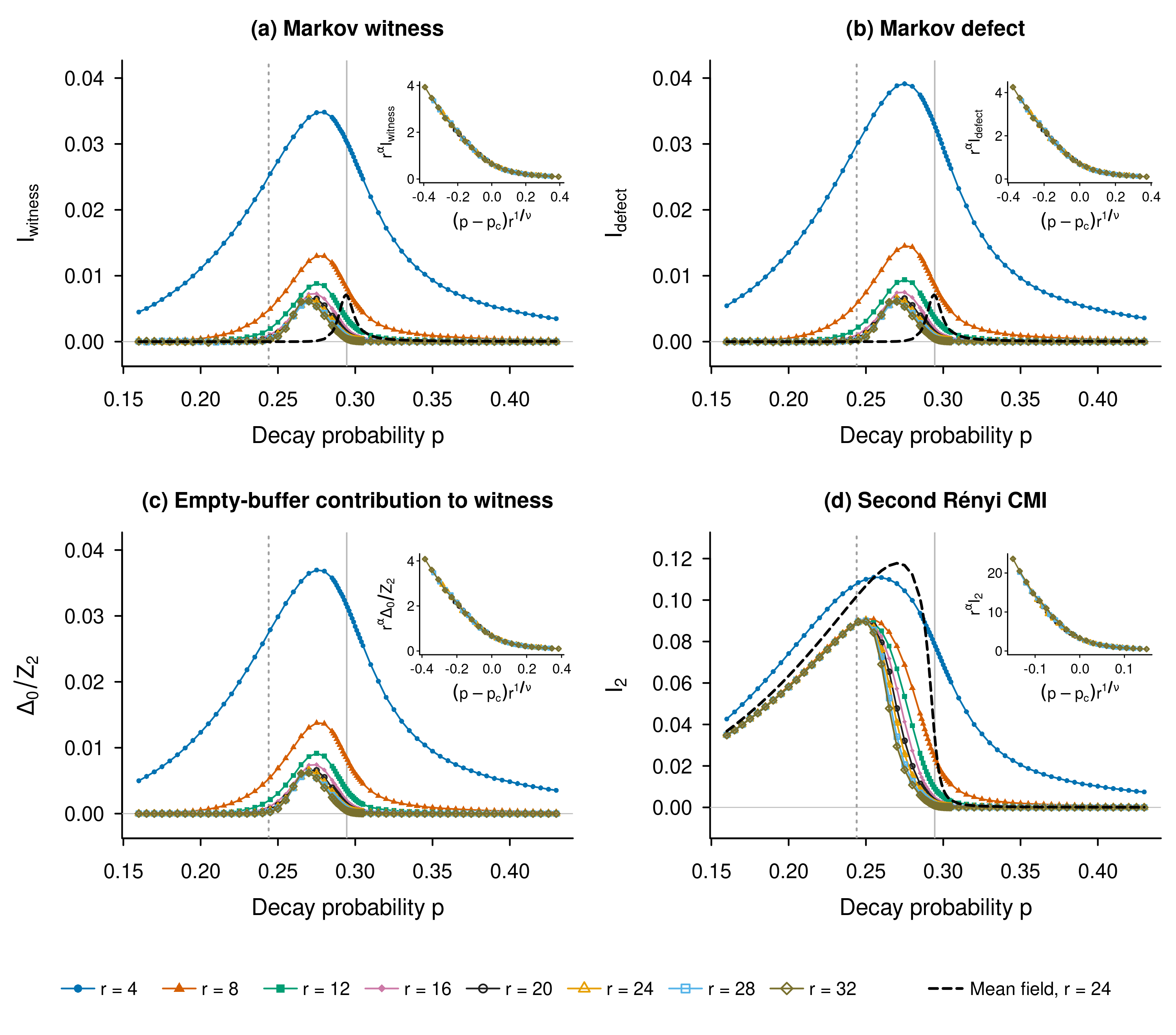}
 \caption{Various conditional correlations for the quasistationary state of one-dimensional directed percolation. The symbols show Monte Carlo measurements for various separations $r=|B|+1$ between $A$ and $C$, \textcolor{DPcollision}{with $L_x=16r$ ranging from $64$ to $512$ sites.}
 	The dashed curves in (a), (b) and (d) correspond to mean-field predictions at $r=24$ using the measured activity, with no fitting parameters. Panel (c)
 	shows the contribution of the empty configuration of $B$ to the Markov witness. The insets show the approximate scaling collapse close to the absorbing transition. Error bars denote
 	one standard error. The dotted and solid vertical lines mark the collision transition at $p_c^{(2)}\simeq 0.244$ and the absorbing transition at $p_c\simeq 0.2945$, respectively. See the main text and Appendix~\ref{app:numerics} for details of the Monte Carlo simulations and scaling collapse.}
 \label{fig:dp1}
\end{figure*}

\textcolor{DPcollision}{The conditional correlation in square brackets in Eq.~\eqref{eq:empty-witness} thus approaches a positive constant for any $0<p<p_c$. It remains to determine the fraction of collisions in which $B$ is empty, namely $P(B=0)^2/P_2(B)$. We show that this fraction approaches unity as $p\uparrow p_c$, uniformly in $r$ (Theorem~\ref{thm:dp-dominance}, Appendix~\ref{app:dp-dominance}). Thus we can take $r\to\infty$ first, in which case an empty $B$ is exponentially rare in a single snapshot.}

\textcolor{DPcollision}{Let $p_f$ denote the lower end of the interval below $p_c$ in which this fraction remains nonzero as $r\to\infty$. In Appendix~\ref{app:dp-dominance} \textcolor{DPcollision}{we obtain a rigorous lower bound on $p_c-p_f$ in terms of the density $\rho$ of active sites on the surviving sublattice.} Using the critical behavior of $\rho$~\cite{jensen1995series}, we estimate this lower bound to be $1.9\times10^{-4}$, though, as we will soon see, the range is expected to be much wider, extending all the way down to $p \approx 0.244$. Throughout $p_f<p<p_c$, Eq.~\eqref{eq:dp-witness-active} thus gives a nonzero lower bound on $\tilde I_{\mathrm{defect}}$. For the witness, the other configurations could in principle cancel this contribution. However, we can rule out such cancellations throughout a finite interval below $p_c$ (Appendix~\ref{app:dp-ends}). In this interval, a finite fraction of collisions involve a nonempty $B$, but the active sites are typically confined to its two ends. Even one active site tells us which sublattice survives, and on this sublattice the two ends become independent given the long empty interval between them. Thus the contribution of all nonempty configurations to both measures vanishes as $r\to\infty$, leaving just Eq.~\eqref{eq:dp-witness-active}. Our Monte Carlo results discussed below strongly suggest that this holds throughout the interval $p_f<p<p_c$.}

\textcolor{DPcollision}{For \emph{odd} separations, $p_f$ marks the onset of a nonzero large-distance limit for both measures. Since $A$ and $C$ belong to opposite sublattices, even one active site in $B$ tells us which of the two is necessarily inactive. Thus only an empty $B$ contributes to either numerator. In this case either sublattice is equally likely to survive, so that at large $r$, $P(a=1\mid B=0)=P(c=1\mid B=0)\simeq(1-e^{-\sigma})/2$. Since $A$ and $C$ can never be simultaneously active, we obtain (Appendix~\ref{app:dp-active})}
\begin{equation*}
 \textcolor{DPcollision}{I_{\mathrm{witness}}=-\tilde I_{\mathrm{defect}}
 \simeq -\frac{P(B=0)^2}{P_2(B)}\frac{(1-e^{-\sigma})^2}{4}.}
\end{equation*}

\textcolor{DPcollision}{In contrast, the weight of this same configuration in CMI is simply $P(B=0)$, which is exponentially small in $r$. Since for odd separations only an empty $B$ contributes to CMI, the latter decays exponentially throughout the active phase. For even separations, let us again take $A$ and $C$ to be even sites. If there is an active odd site in $B$, both $A$ and $C$ are necessarily inactive.} Let $I_{\rm sub}(r/2)$ denote the CMI between $A$ and $C$ given the intervening even sites, calculated using all snapshots in which the even sublattice survives, including those with $B$ empty. Since this sublattice survives with probability $1/2$, the nonempty configurations of $B$ contribute at most $\tfrac12 I_{\rm sub}(r/2)$. Using $I(A:C\mid B=0)\leq\log 2$, we thus obtain
\begin{equation*}
 I(A:C\mid B)\leq \tfrac12 I_{\rm sub}(r/2)+P(B=0)\log 2.
\end{equation*}
The numerical results for DP with staggered updates in Ref.~\cite{chen_grover_dp} suggest that $I_{\rm sub}(r/2)$ decays exponentially with $r$ throughout the active phase. We thus expect short-range CMI for even separations as well. \textcolor{DPcollision}{In contrast, by Theorem~\ref{thm:square}, the nonzero lower bound on the defect for $p_f<p<p_c$ implies that the CMI of the squared distribution $Q\propto P^2$ remains nonzero at arbitrarily large separations throughout this interval.}

\textcolor{DPcollision}{\textbf{Locality of the effective Hamiltonian.}}  Since the Markov defect is long-ranged for $p_f<p<p_c$, so is the effective Hamiltonian $-\log P(a,b,c)$ (Theorem~\ref{thm:locality}). Remarkably, we can extend this conclusion about
the effective Hamiltonian to the \emph{entire active phase}. Indeed, comparing Eqs.~\eqref{eq:empty-witness} and~\eqref{eq:dp-witness-active}, we see that at large even separations,
\begin{align*}
&P(a=c=1\mid B=0)-P(a=1\mid B=0)^2\\
&\qquad\simeq\frac{e^{-\sigma}(1-e^{-\sigma})^2}{(1+e^{-\sigma})^2}.
\end{align*}
The right hand side is a positive constant for any $0<p<p_c$. Note that although the QS distribution forbids configurations with activity on both sublattices, for an empty $B$ and even separation between $A$ and $C$, all four choices of $a,c$ have nonzero probability. Thus, by Eq.~\eqref{eq:fixed-b-flip-bound}, flipping $C$ changes the energy cost of flipping $A$ by a finite amount even
at arbitrarily large distances. We emphasize that this result establishes nonlocality of the effective Hamiltonian even among configurations with finite energies.

\begin{figure*}[t]
 \centering
 \includegraphics[width=\textwidth]{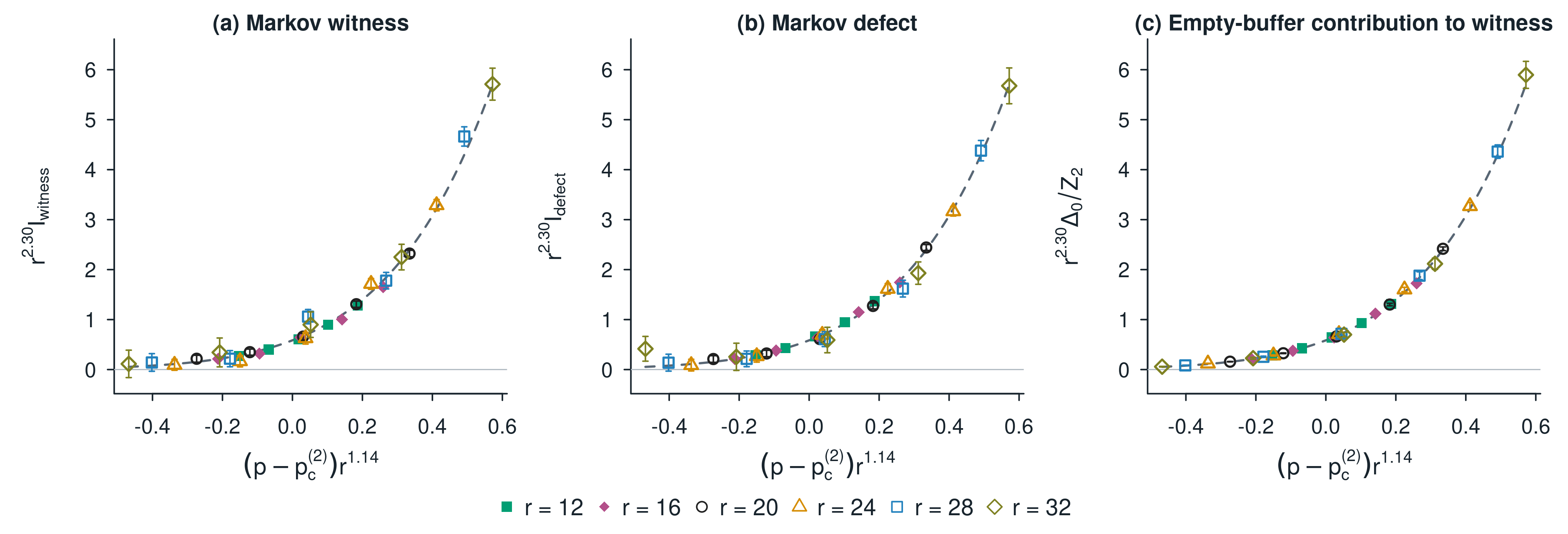}
 \caption{Scaling collapse of the data in Fig.~\ref{fig:dp1}(a)--(c) close to the collision transition in 1d DP. We fix $p_c^{(2)}=0.244$ and obtain the exponents and the dashed curve by fitting only the data in (c). Error bars denote one standard error.}
 \label{fig:dp1-collision}
\end{figure*}

\textcolor{DPcollision}{Even if the spins on the surviving sublattice were completely independent, we would obtain a nonzero conditional correlation between $A$ and $C$ for an empty $B$, simply because finding $A$ active tells us which sublattice survives.} One may therefore wonder whether the nonlocality of the effective Hamiltonian is simply a consequence of averaging over the two sublattices. In fact, we can rule out a
local effective Hamiltonian even if we restrict ourselves to the surviving sublattice. Long ago, Ref.~\cite{toom1972invariant} ruled out a strictly finite-range Hamiltonian for this problem.
Subsequently, Ref.~\cite{depoorter2006stavskaya} established that deep in the active phase the distribution is \emph{weakly} Gibbsian, with exponentially decaying interactions for
\textit{typical} configurations, but conjectured that long empty intervals preclude a genuinely Gibbsian description (Remark~6.1 therein). Our results confirm this conjecture. Indeed,
as we show in Appendix~\ref{app:dp-ends} [Eq.~\eqref{eq:dp-insertion-energy}], throughout the active phase the energy cost of activating a site in the middle of an otherwise empty interval
diverges at least logarithmically with the length of the interval, which is impossible for uniformly absolutely summable interactions.

\textbf{The collision transition.} \textcolor{DPcollision}{Ref.~\cite{harada_kawashima2019} identified a singularity in the second R\'enyi entropy density at $p_c^{(2)}\simeq0.244$ (in our convention for $p$), well before the absorbing transition at $p_c\simeq0.2945$. They argued that for $p_c^{(2)}<p<p_c$, one obtains the correct second R\'enyi entropy density by retaining \emph{only} the empty configuration in $P_2(B)=\sum_b P(b)^2$. It is thus natural to conjecture that $p_c^{(2)}$ is also the point at which an empty $B$ begins to account for a finite fraction of all collisions at arbitrarily large separations, i.e., $p_f=p_c^{(2)}$.}
Indeed, for the largest separations studied, both the witness and defect begin to rise appreciably very close to $p_c^{(2)}$ [Fig.~\ref{fig:dp1}(a) and (b)].

\textcolor{DPrevision}{A heuristic explanation why an empty $B$ can dominate collisions is as follows. Let us consider $r\gg\xi_\perp$, where $\xi_\perp$ is the spatial correlation length. A typical configuration of $B$
contains $k\simeq\rho r/2$ active sites, where $\rho \sim (p_c-p)^\beta$. \textcolor{DPcollision}{Since each site is independently forced to be inactive with probability $p$, $P(b)\leq(1-p)^k$ for any configuration $b$ with at least $k$ active sites. Summing $P(b)^2\leq(1-p)^kP(b)$ over all such configurations, we find that their total contribution to $P_2(B)$ is at most $(1-p)^k\simeq\exp[-c_1 r(p_c-p)^\beta]$. In contrast, the probability that $B$ is empty in both snapshots scales as $\exp(-\sigma r)\sim\exp[-c_2 r(p_c-p)^{\nu_\perp}]$, where we have used the expectation that $\sigma\sim1/\xi_\perp$ near $p_c$~\cite{harada_kawashima2019}.} Since $\nu_\perp\simeq1.097>\beta\simeq0.276$, the latter is exponentially larger sufficiently close to $p_c$.}

\textcolor{DPrevision}{\textcolor{DPcollision}{As mentioned earlier, Theorem~\ref{thm:dp-dominance} in Appendix~\ref{app:dp-dominance} shows that the fraction of empty collisions approaches unity as $p$ approaches $p_c$ from below.} Expanding Eq.~\eqref{eq:dp-witness-active}, we thus find that at large even separations both measures vanish as $\sigma^2/4$, half the corresponding value of $I_2$ (Appendix~\ref{app:dp-active}). \textcolor{DPcollision}{All three quantities should therefore vanish as $\xi_\perp^{-2}$.}}

\textbf{Monte Carlo results.} Figure~\ref{fig:dp1} shows our results for the QS distribution on a ring of $L_x=16r$ sites, with $r=4,8,\ldots,32$~\footnote{Since we employ periodic boundary conditions, there is another path connecting $A$ and $C$ that does not pass through $B$. However, this path is 15 times longer than the one	passing through $B$, and we expect its contribution to conditional correlations to be negligible.}. Comparing panels (a)--(c), we see that at large $r$ the witness, the defect and the contribution of an empty $B$ to the witness nearly coincide  all the way down to	the vicinity of the collision transition at $p_c^{(2)}\simeq0.244$. This is in line with Theorem~\ref{thm:dp-ends} mentioned earlier which establishes this coincidence throughout a finite interval below $p_c$ in the limit of large even separations.

Let us consider, for instance, $p=0.27$ and $r=24$. Our Monte Carlo simulations give $P(B=0)\simeq 2.817\%$ and $P_2(B)\simeq 0.120\%$, so that $66.1\%$ of all collisions involve an empty $B$. \textcolor{DPcollision}{For the witness and defect we obtain $0.00653(10)$ and $0.00651(11)$, respectively. Retaining only the term with $B=0$ in the numerator of Eq.~\eqref{eq:counts}, we obtain $\Delta_0/Z_2=0.00654(10)$.} Thus these collisions account for essentially the entire witness. Even the sum of the absolute values $\sum_{b\ne 0}|\Delta_b|$ is only $5.6\%$ of $|\Delta_0|$, before subtracting the counting background. Thus there is very little cancellation and the computationally much cheaper Markov witness works quite well here. Similarly, at $p=0.255$ and the same $r$, collisions with an empty $B$ account for only $11.9\%$ of all collisions but about $99\%$ of the witness. 

As shown in Fig.~\ref{fig:dp1-collision}, close to the collision transition the witness, the defect and the contribution of an empty $B$ to the witness all collapse reasonably well onto a single curve. Table~\ref{tab:dp1-summary} summarizes our results on either side of the collision transition and at the absorbing transition.

\begin{table*}[t]
 \caption{Expected behavior in 1d DP at large even $r$, with $r/\textcolor{DPcollision}{L_x}$ fixed at $p_c$. The first two rows refer to the numerators and denominators in Eqs.~\eqref{eq:dcoll} and~\eqref{eq:dabs}. The dash indicates that the signal at large $r$ is too small to determine these fractions reliably.}
 \label{tab:dp1-summary}
 \begin{ruledtabular}
 \begin{tabular}{lccc}
 & $0<p<p_c^{(2)}$ & $p_c^{(2)}<p<p_c$ & $p=p_c$\\
 \hline
 Fraction of denominator from $B=0$ & Exponentially small in $r$ & Strictly between 0 and 1 & Approaches 1\\
 Fraction of each numerator from $B=0$ & -- & Approaches 1 & Approaches 1\\
 $I_{\mathrm{witness}}$ and $\tilde I_{\mathrm{defect}}$ & Both vanish & Same positive constant & $I_{\mathrm{witness}}\simeq\tilde I_{\mathrm{defect}}\sim 1/r^2$\\
 $I_2$ & Positive constant & Positive constant & $\simeq 2I_{\mathrm{witness}}$
 \end{tabular}
 \end{ruledtabular}
\end{table*}

\textbf{Comparison with mean-field theory.} It is instructive to see which of the above results can be understood within a simple mean-field approximation in which each site on the surviving sublattice is independently active
with probability $\rho$. To calculate $P_2(B)$, recall that for $A$ and $C$ both even, $B$ contains $r/2-1$ even sites and $r/2$ odd sites. With probability $1/4$, activity in both snapshots is confined to even sites. The snapshots then trivially agree on all odd sites, while the probability that they agree on a given even site is $\lambda_2=\rho^2+(1-\rho)^2$. Thus they agree throughout $B$ with probability $\lambda_2^{r/2-1}$. Similarly, with probability $1/4$, activity in both snapshots is confined to odd sites, in which case the probability of agreement is $\lambda_2^{r/2}$. Finally, with probability $1/2$, activity is confined to different sublattices in the two snapshots. For $B$ to be identical in both, all $r/2-1$ even sites in one snapshot and all $r/2$ odd sites in the other must be inactive, i.e., $B$ must be completely empty in both snapshots. Note that in the QS distribution every such snapshot necessarily has at least one active site outside $B$. Adding the three contributions, we obtain
\begin{equation}
 P_2(B)=\frac{\lambda_2^{r/2-1}+\lambda_2^{r/2}}{4}
       +\frac{(1-\rho)^{r-1}}{2}.
 \label{eq:dp-mf-buffer}
\end{equation}

Let us now calculate the Markov witness and defect within this approximation. If $B$ contains even one active site, $A$ and $C$ are conditionally independent. Thus only the configuration in which $B$ is empty contributes to either quantity. Recall that we chose both $A$ and $C$ to be even sites. Thus for either of them to be active, the even sublattice must have survived. The probability of finding $B$ empty is $(1-\rho)^{r/2-1}$ if the even sublattice survives and $(1-\rho)^{r/2}$ if the odd sublattice survives. Since the two possibilities are equally likely to begin with, the probability that the even sublattice survived given that $B$ is empty is simply $1/[1+(1-\rho)]=1/(2-\rho)$. In this case $A$ is active with probability $\rho$ and both $A$ and $C$ are active with probability $\rho^2$. Thus the difference in square brackets in Eq.~\eqref{eq:empty-witness} is $ \frac{\rho^2}{2-\rho}-\left(\frac{\rho}{2-\rho}\right)^2
 =\frac{\rho^2(1-\rho)}{(2-\rho)^2}$. Using $P(B=0)=(1-\rho)^{r/2-1}(2-\rho)/2$, we obtain
\begin{equation}
 I_{\mathrm{witness}}=\tilde I_{\mathrm{defect}}
 =\frac{\rho^2(1-\rho)^{r-1}}{4P_2(B)}.
 \label{eq:dp-mf-witness}
\end{equation}
Notice that replacing $\rho$ by $1-e^{-\sigma}$ in $\rho^2(1-\rho)/(2-\rho)^2$ gives precisely the conditional correlation for an empty $B$ in Eq.~\eqref{eq:dp-witness-active}. Indeed, $1-e^{-\sigma}$ is the probability that the site following a long empty interval on the surviving sublattice is active. However, since $(1-\rho)^2<\lambda_2$ in Eq.~\eqref{eq:dp-mf-buffer}, the fraction of collisions with an empty $B$ and hence both measures decay exponentially with $r$ throughout the active phase in mean-field theory. Thus we miss the collision transition altogether. In contrast, in our Monte Carlo simulations at $p=0.27$, doubling $r$ from $16$ to $32$ decreases the witness by only about $15\%$.

The dashed curves in Fig.~\ref{fig:dp1}(a) and (b) show the mean-field prediction at $r=24$ using the measured $\rho$, which is simply twice the density of active sites on the chain shown in Fig.~\ref{fig:dp-activity}(a). At $p=0.27$ and $r=24$, for instance, the measured $\rho\simeq0.503$ gives $P(B=0)=[(1-\rho)^{11}+(1-\rho)^{12}]/2\simeq0.034\%$, which, together with Eq.~\eqref{eq:dp-mf-buffer}, implies that empty buffers account for only $0.064\%$ of all collisions, as compared to $66.1\%$ in our simulations. Correspondingly, mean-field theory gives $0.000035$ for both measures, about $200$ times smaller than what we find numerically. Physically, active sites tend to cluster together, leaving behind much larger empty intervals than one would expect from mean-field
theory. Furthermore, any two snapshots with an empty $B$ necessarily agree in $B$, whereas two snapshots with a nonempty $B$ must have precisely the same arrangement of active sites to
contribute to a collision.

\textcolor{DPcollision}{In contrast, mean-field theory does explain why $I_2$ is nonzero and essentially independent of $r$ deep in the active phase [Fig.~\ref{fig:dp1}(d)].} To calculate $I_2$, we need $S_2(B), S_2(AB), S_2(BC)$ and $S_2(ABC)$. Recall that $S_2(X)=-\log P_2(X)$, where $P_2(X)$ is the probability that two independent snapshots agree in region $X$. Since $(1-\rho)^2<\lambda_2$, we can neglect the last term in Eq.~\eqref{eq:dp-mf-buffer} for large $r$. Noting that $AB$ and $BC$ each contain $r/2$ even and $r/2$ odd sites, while $ABC$ contains $r/2+1$ even and $r/2$ odd sites, we similarly obtain
\begin{align*}
 P_2(AB)=P_2(BC)&\simeq \frac{\lambda_2^{r/2}}{2},\\
 P_2(ABC)&\simeq \frac{\lambda_2^{r/2+1}+\lambda_2^{r/2}}{4}.
\end{align*}
Substituting in the expression for $I_2$, we see that all factors of $\lambda_2^{r/2}$ cancel, giving
\begin{equation}
 I_2^\infty(p)\equiv\lim_{r\to\infty}
 \log\frac{P_2(ABC)P_2(B)}{P_2(AB)P_2(BC)}
 =\log\frac{(1+\lambda_2)^2}{4\lambda_2}.
 \label{eq:dp-parity-plateau}
\end{equation}
It is worth emphasizing that a single active site anywhere in $B$ tells us which sublattice survives. Once we know this, $A$ and $C$ are independent within our mean-field approximation, and therefore the Shannon CMI $I_1$ decays to zero exponentially fast as $r \to \infty$. In contrast, as just discussed, $I_2$ remains nonzero at arbitrarily large distances.

The dashed curve in Fig.~\ref{fig:dp1}(d) shows the mean-field result for $r=24$, retaining all three contributions to each collision probability and using the measured $\rho$. The agreement is reasonable deep in the active phase. Beyond $p\simeq0.24$, however, the curves for different $r$ begin to separate from each other and $I_2$ falls well below the mean-field estimate.

\textbf{Conditional correlations at criticality.} At $p=p_c$,  on general grounds we expect CMI to scale as $I(A:C\mid B)\sim(|A|/|B|)^2$ for $a\ll |A|=|C|\ll |B|$ where $a$ is the lattice cutoff~\cite{chen_grover_cutoff}. For single sites $A$ and $C$, we expect a
$1/r^2$ decay at fixed $r/L_x$. The same exponent was observed numerically for DP in different scaling limits~\cite{chen_grover_dp,wang2026universal}. Let's next consider the Markov witness and defect for even separations. As in the active phase, we first calculate the contribution of an empty $B$ to the witness, Eq.~\eqref{eq:dp-witness-intervals}, using a scaling argument similar to that in Ref.~\cite{chen_grover_cutoff}.
At criticality, we expect the probability of finding an empty interval of length $r$ to be a smooth function of $r/\textcolor{DPcollision}{L_x}$. Let us therefore write $P(AB=0)=F(r/\textcolor{DPcollision}{L_x})$. Since either sublattice
survives with equal probability, removing $A$ from $AB$ reduces the number of sites on the surviving sublattice by one with probability $1/2$, and leaves it unchanged otherwise.
Similarly for adding $C$ to $AB$. Thus, denoting $x=r/\textcolor{DPcollision}{L_x}$, we have
$P(B=0)=\frac{F(x-2/\textcolor{DPcollision}{L_x})+F(x)}{2}, P(ABC=0)=\frac{F(x+2/\textcolor{DPcollision}{L_x})+F(x)}{2}$.
Taylor expanding, we obtain $P(B=0)P(ABC=0)-P(AB=0)^2
\simeq\frac{2F(x)F''(x)-F'(x)^2}{\textcolor{DPcollision}{L_x^2}}$. Since $P_2(B)\geq P(B=0)^2$ remains nonzero at fixed $r/\textcolor{DPcollision}{L_x}$, we expect the contribution of the empty configuration to the witness to decay as $1/r^2$. 

\begin{figure}[t]
 \centering
 \includegraphics[width=\columnwidth]{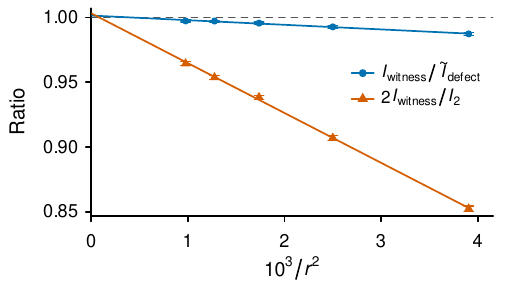}
 \caption{Ratios of conditional correlators in 1d DP at $p \, (\approx p_c) =0.295$ and $\textcolor{DPcollision}{L_x}=16r$. Linear fits in $1/r^2$ for $16\leq r\leq32$ (solid lines) extrapolate close to unity as $r \to \infty$ (dashed line), as expected based on theoretical considerations in the main text. For $I_{\mathrm{witness}}/\tilde I_{\mathrm{defect}}$, we simply substitute the observed frequencies for the probabilities in Eqs.~\eqref{eq:dcoll} and~\eqref{eq:dabs}. Error bars denote twice the jackknife standard error.}
 \label{fig:dp1-ratios}
\end{figure}

\textcolor{DPrevision}{In Appendix~\ref{app:dp-critical} we argue that if the probability of a nonempty collision tends smoothly to zero as a function of $r/\textcolor{DPcollision}{L_x}$, the contribution of all nonempty configurations to the witness and defect decays faster than $1/r^2$. We thus expect $\tilde I_{\mathrm{defect}}\simeq |I_{\mathrm{witness}}|\sim 1/r^2$. Interestingly, the same argument predicts that to leading order $I_2$ is twice the Markov witness. Figure~\ref{fig:dp1-ratios} shows how well both predictions hold at $p=0.295$, close to $p_c$.} Furthermore, the approximate scaling
collapse shown in the insets of Fig.~\ref{fig:dp1}(a)--(c) yields $\alpha\simeq 2.1$, close to our prediction of $\alpha=2$.

\textcolor{DPrevision}{It is worth pointing out that we expect these power laws to survive the continuum limit~\cite{chen_grover_cutoff}. Indeed, let us take $A$ and $C$ to be intervals of length $\ell$ each and ask whether each of them is empty. For these two binary variables, Eq.~\eqref{eq:dp-witness-intervals} still gives the contribution of an empty $B$, but now the arguments of the scaling function $F$ differ by $\ell/\textcolor{DPcollision}{L_x}$. Since almost all collisions involve an empty $B$, the same Taylor expansion as above gives a witness and defect of order $(\ell/\textcolor{DPcollision}{L_x})^2$ for $\ell\ll |B|$ at fixed $|B|/\textcolor{DPcollision}{L_x}$.}

\subsection{Two-dimensional directed percolation}
\label{sec:dp2}

\begin{figure*}[t]
 \centering
 \includegraphics[width=\textwidth]{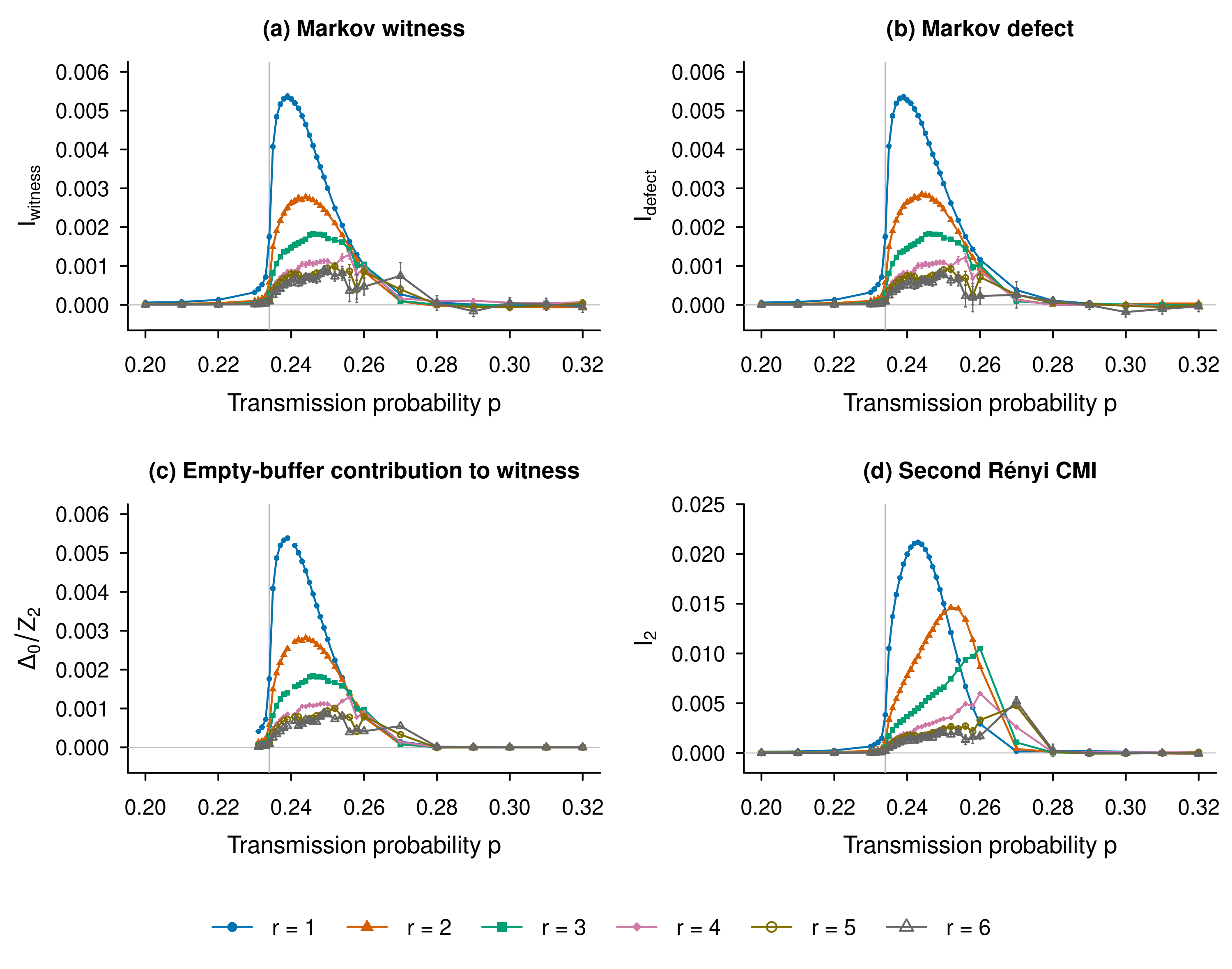}
 \caption{Various conditional correlations for the quasistationary state of two-dimensional DP on a $1024\times 6$ lattice. The symbols show Monte Carlo
 	measurements for strip widths $r=1,\ldots,6$. As in Fig.~\ref{fig:dp1}, panel (c) shows the contribution of the empty configuration of $B$ to the Markov witness. Error bars in (a), (b) and (d)
 	denote one standard error. The vertical line marks the approximate location of the absorbing transition on the ladder, $p\simeq 0.234$. See the main text and Appendix~\ref{app:numerics} for details of the Monte Carlo simulations.}
 \label{fig:dp}
\end{figure*}

One of our motivations for introducing the Markov witness and defect is to study conditional correlations beyond one dimension using Monte Carlo. As a first example, let us consider DP in the multi-leg ladder geometry in Fig.~\ref{fig:strip-geometry}. At each time step, an active site can transmit activity to itself and to each of its four nearest neighbors, independently with probability $p$. Thus, if a site has $k$ active neighbors at time $t$, counting the site itself, it is active at time $t+1$ with probability $1-(1-p)^k$. Note that, unlike in the one-dimensional model, increasing $p$ now favors activity.

Figure~\ref{fig:dp} shows our results for the QS distribution with $L_x=1024$ and $L_y=6$, where the density of active sites rises sharply near $p\simeq 0.234$ [Fig.~\ref{fig:dp-activity}(b)]. To get a sense of the number of samples involved, let us consider our widest strip, $r=6$. Including $A$ and $C$, we have $38$ spins and thus $K=2^{38}$ possible configurations. For this example, the worst-case estimates discussed in Sec.~\ref{sec:diagnostics} give $K/\log K\simeq 10^{10}$ samples for the Shannon entropy $S(ABC)$ and $\sqrt K\simeq 5\times 10^5$ for the collision probability $P_2(ABC)$. Resolving a small difference between two collision probabilities requires more samples. At $p=0.25$, we obtain both the witness and defect with a relative statistical uncertainty of about $10\%$ using $5\times 10^8$ observations, measuring $ABC$ at $32$ different positions in each snapshot.

What is quite striking is that an empty $B$ accounts for almost the entire witness close to the absorbing transition [Fig.~\ref{fig:dp}(a) and (c)], just as in 1d DP. For the same example of $r=6$ and $p=0.25$, we find that $B$ is empty in only $0.26\%$ of the observations. Yet, of all pairs of observations that agree in $B$, $93\%$ have $B$ empty, and these pairs account for $99\%$ of the witness! Comparing panels (a) and (b), we see that the witness and defect again nearly coincide close to the transition, suggesting that we lose very little due to cancellations when we use the computationally much cheaper witness.

The behavior of $I_2$, however, is quite different. Recall that in 1d we traced the plateau in $I_2$ deep in the active phase to the fact that activity in any given snapshot is confined to one of the two sublattices. In fact, a single active site anywhere in $B$ tells us which sublattice survived. In our 2d DP model, an active site can remain active while also activating its neighbors, so that both sublattices can be active in the same snapshot. It is therefore perhaps not surprising that we see no indication of such a plateau in Fig.~\ref{fig:dp}(d).

\textcolor{DPrevision}{Of course, at fixed $L_y$ we still have a quasi-one-dimensional system. It would be interesting to see whether the dominance of the empty configuration and the near coincidence of the witness and defect persist in the two-dimensional limit, where $L_y$ grows along with $r$.}

\subsection{Toom's cellular automaton}

\begin{figure*}[t]
 \centering
 \includegraphics[width=\textwidth]{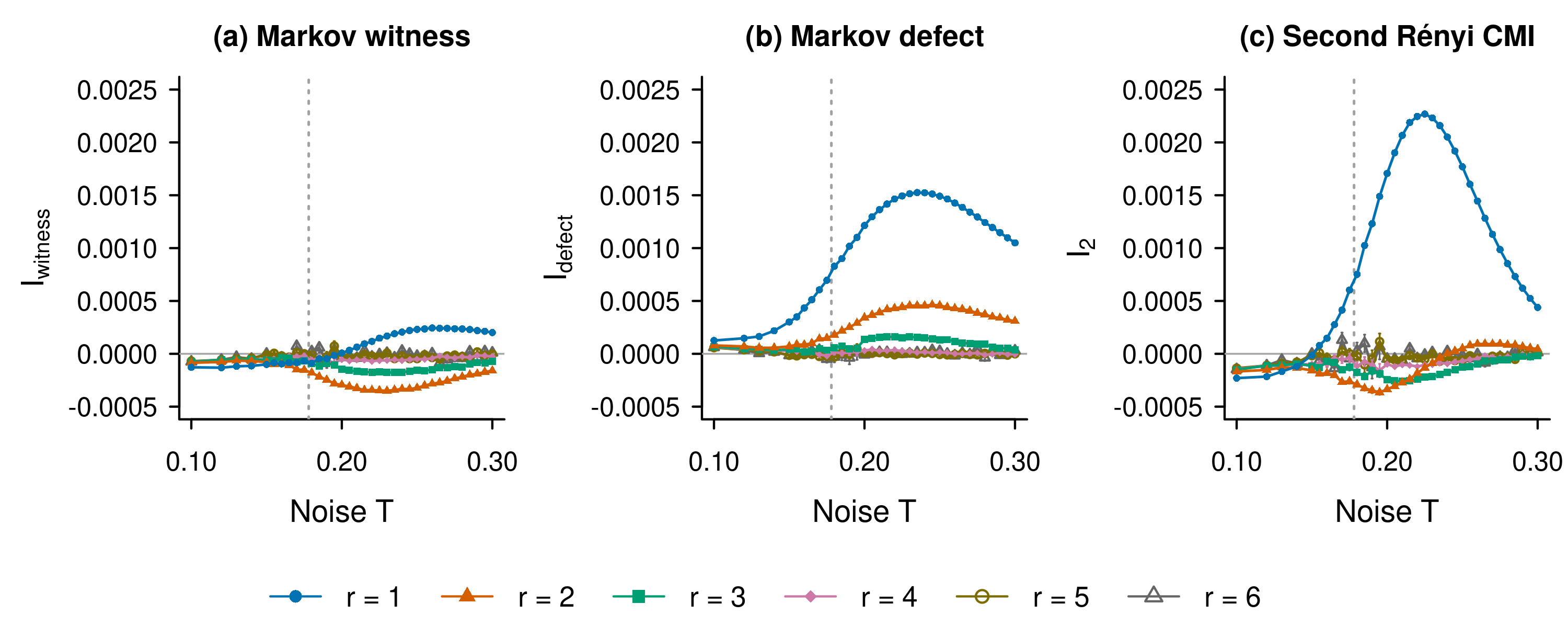}
\caption{Various conditional correlations for the steady state of Toom's cellular automaton on a \textcolor{DPcollision}{$1024\times 6$ lattice}. The symbols show Monte Carlo measurements for strip widths $r=1,\ldots,6$ and the error bars denote one standard error. The dotted vertical line marks the critical noise $T_c\simeq 0.178$ on the infinite square lattice~\cite{makowiec2003spontaneous}. Note that all three panels have the same vertical scale. See the main text and Appendix~\ref{app:numerics} for
	details of the Monte Carlo simulations.}
 \label{fig:toom}
\end{figure*}

\begingroup
\color{DPrevision}
We finally consider Toom's cellular automaton~\cite{toom,lebowitz_maes_speer}. We place an Ising spin $s=\pm1$ at each site of a square lattice. A single time step consists of applying two channels in succession. The first channel is deterministic and corresponds to the so-called NEC (North-East-Center) rule applied
simultaneously to all sites: $s(x,y)\mapsto \textrm{Maj}(s(x,y),s(x+1,y),s(x,y+1))$, where Maj denotes the majority value. The second channel is stochastic and simply flips each of the resulting spins independently with probability $T/2$. Thus, at $T=0$ both the all-up and the all-down configurations are steady states, while at $T=1$ we obtain a completely random configuration in a single time step. Remarkably, in the thermodynamic limit both ordered states survive the addition of weak noise, even if the noise slightly favors one of them~\cite{toom}. Here we restrict ourselves to noise that preserves the Ising symmetry.

 Figure~\ref{fig:toom} shows our Monte Carlo results in the same multi-leg ladder geometry as for 2d DP. While the witness and defect nearly coincided close to the absorbing transition in DP, here the contributions to the witness from different configurations of $B$ have strong cancellations. For instance, at $T=0.20$ and $r=1$, the Markov defect is about $160$ times as large as the magnitude of the witness! At $T=0.225$, the witness even changes sign as we increase $r$ from $1$ to $2$ [Fig.~\ref{fig:toom}(a)].

One can understand the qualitative features of our numerics using a continuum field theory approach. As we increase $T$, we expect a transition out of the ordered phase in the universality class of the equilibrium Ising model~\cite{grinstein1985pca,he1990generic}. Recall that for the Ising model in equilibrium, the witness and defect vanish identically even at criticality. To understand how conditional correlations arise in Toom's model, let us consider the following Langevin equation for the coarse-grained magnetization $\phi$~\cite{he1990generic,chen_grover_cutoff}:
\begin{align}
 \partial_t\phi={}&\nabla^2\phi-m^2\phi-\frac{u}{6}\phi^3 \nonumber\\
 &+v(\partial_x^3+\partial_y^3)\phi+\zeta .
 \label{eq:toom-continuum}
\end{align}
Here $\zeta$ is Gaussian white noise and $m^2$ tunes the transition. For $v=0$ the steady state is simply the Gibbs state of the local $\phi^4$ theory. The term proportional to $v$ distinguishes north-east from south-west, much as the majority rule does. For $u=0$, however, it only changes the phase of each Fourier mode in the bulk, leaving its steady-state variance unchanged. We therefore need \emph{both} $u$ and $v$ to generate conditional correlations in this theory.

Let us first express the witness and defect in terms of spin correlations. The difference of conditional probabilities in Eq.~\eqref{eq:dcoll} is simply the covariance of $(1+a)/2$ and $(1+c)/2$ at fixed $b$. Thus
\begin{align*}
 I_{\mathrm{witness}}&=\frac{\sum_b P(b)^2\operatorname{Cov}(a,c\mid b)}{4\sum_b P(b)^2},\\
 \tilde I_{\mathrm{defect}}&=\frac{\sum_b P(b)^2|\operatorname{Cov}(a,c\mid b)|}{4\sum_b P(b)^2},
\end{align*}
where $P(b)$ is the steady-state probability of finding configuration $b$ in region $B$ and $\operatorname{Cov}(a,c\mid b)=\langle ac\rangle_b-\langle a\rangle_b\langle c\rangle_b$ is the covariance of the two spins at fixed $b$. Let us place $B$ in the middle of the cylinder. A $180^\circ$ rotation about the midpoint of $A$ and $C$ interchanges the two spins and takes $v$ to $-v$ in Eq.~\eqref{eq:toom-continuum}. Since the covariance is symmetric under this interchange, to linear order in $v$ the contributions from $b$ and its rotated configuration cancel in the witness but add in the defect. Thus the leading orders allowed by symmetry are
\begin{equation}
 \tilde I_{\mathrm{defect}}=O(u|v|),\qquad
 I_{\mathrm{witness}}=O(uv^2).
 \label{eq:toom-hierarchy-main}
\end{equation}

To estimate how the witness and defect decay with $r$ at criticality, let us calculate the covariance for a given $b$. We let the system evolve from $t=-\infty$ and evaluate equal-time correlations at $t=0$. Writing $D_3=\partial_x^3+\partial_y^3$, the Martin-Siggia-Rose-Janssen-De Dominicis action for Eq.~\eqref{eq:toom-continuum} is~\cite{martin1973statistical,janssen1976lagrangean,dominicis1976techniques}
\begin{align*}
 \mathcal S=\int_{-\infty}^0 dt\int d^d x\,\Big[&
 \tilde\phi(\partial_t-\nabla^2+m^2-vD_3)\phi\\
 &+\tfrac{u}{6}\tilde\phi\phi^3-\tilde\phi^2\Big],
\end{align*}
where $\tilde\phi$ is the response field and we have chosen $\langle\zeta(\mathbf x,t)\zeta(\mathbf 0,0)\rangle=2\delta^d(\mathbf x)\delta(t)$.

We can eliminate $v$ from the Gaussian part of the action by writing $\phi=e^{vtD_3}\psi$ and $\tilde\phi=e^{vtD_3}\tilde\psi$. This change of variables leaves the field configuration at $t=0$ unchanged, while $(\partial_t-vD_3)\phi=e^{vtD_3}\partial_t\psi$. In the bulk, $e^{vtD_3}$ commutes with $\nabla^2$ and preserves inner products since $D_3$ is antisymmetric. Thus the change in the action relative to $v=0$ is simply
\begin{equation*}
 \delta\mathcal S=\frac{u}{6}\int_{-\infty}^0dt\int d^d x\,
 \big[(e^{vtD_3}\tilde\psi)(e^{vtD_3}\psi)^3-\tilde\psi\psi^3\big].
\end{equation*}

Let us now fix the field configuration in region $B$ to be $b$ only at $t=0$. We use the subscript $0$ to denote quantities evaluated at $v=0$. Since each history acquires a factor $e^{-\delta\mathcal S}$, for any observable $X$ evaluated at $t=0$ we have
\begin{equation*}
 \langle X\rangle_b=
 \frac{\langle X e^{-\delta\mathcal S}\rangle_{0,b}}
 {\langle e^{-\delta\mathcal S}\rangle_{0,b}}.
\end{equation*}
Subtracting the conditional averages in equilibrium, i.e., writing $\delta a=a-\langle a\rangle_{0,b}$ and $\delta c=c-\langle c\rangle_{0,b}$, leaves the covariance unchanged. Thus
\begin{align*}
 \operatorname{Cov}(a,c\mid b)&=\langle\delta a\,\delta c\rangle_b
 -\langle\delta a\rangle_b\langle\delta c\rangle_b\\
 &\simeq-\langle\delta a\,\delta c\,\delta\mathcal S\rangle_{0,b}.
\end{align*}
Indeed, $\langle\delta a\rangle_{0,b}=\langle\delta c\rangle_{0,b}=0$, so the product of the two averages starts at second order in $\delta\mathcal S$. Further, $\langle\delta a\,\delta c\rangle_{0,b}=0$ since the Gibbs state is Markovian. Thus for $X=\delta a\,\delta c$ we need only expand the numerator to first order, $e^{-\delta\mathcal S}\simeq 1-\delta\mathcal S$.

Since the covariance is already of first order in $\delta\mathcal S$, we can replace $P(b)$ by the equilibrium probability $P_0(b)$ in the witness and defect. We obtain
\begin{align*}
 I_{\mathrm{witness}}&\simeq
 -\frac{\sum_b P_0(b)^2\langle\delta a\,\delta c\,\delta\mathcal S\rangle_{0,b}}{4\sum_b P_0(b)^2},\\
 \tilde I_{\mathrm{defect}}&\simeq
 \frac{\sum_b P_0(b)^2|\langle\delta a\,\delta c\,\delta\mathcal S\rangle_{0,b}|}{4\sum_b P_0(b)^2}.
\end{align*}
Thus for the defect we take the absolute value \emph{after} averaging over equilibrium histories with a given $b$ at $t=0$, but \emph{before} summing over $b$.

Let us now estimate the quantity common to both expressions,
\begin{multline*}
 \langle\delta a\,\delta c\,\delta\mathcal S\rangle_{0,b}
 =\frac{u}{6}\int_{-\infty}^0dt\int d^d x\,\Big\langle\delta a\,\delta c\\
 \times\big[(e^{vtD_3}\tilde\psi)(e^{vtD_3}\psi)^3-\tilde\psi\psi^3\big]\Big\rangle_{0,b}.
\end{multline*}
In $d=4-\epsilon$ spatial dimensions the quartic coupling at the Wilson-Fisher fixed point is $u_*=O(\epsilon)$. Thus to leading order we can use Gaussian scaling in $d=4$ in the integral. Upon rescaling $\mathbf x\to r\mathbf x$ and $t\to r^2t$, we have $\psi\to r^{-1}\psi$, $\tilde\psi\to r^{-3}\tilde\psi$ and $vtD_3\to (v/r)tD_3$. Recall that fixing $b$ at $t=0$ forces the fluctuation $\delta\psi$ to vanish at the boundary of $B$. A small distance $x$ outside $B$, we therefore have $\delta\psi(x)\simeq x\,\partial_n\delta\psi(0)$~\cite{cardy1996scaling}. Since $A$ and $C$ are one lattice spacing outside $B$, the long-wavelength part of each spin fluctuation scales as the normal derivative $\partial_n\delta\psi\sim r^{-2}$.

Expanding the exponentials, let $\delta\mathcal S^{(n)}$ denote the term of order $v^n$ in $\delta\mathcal S$. We thus estimate
\begin{equation*}
\langle\delta a\,\delta c\,\delta\mathcal S^{(n)}\rangle_{0,b}
\sim u_*
\underbrace{r^6}_{dt\,d^4x}
\underbrace{r^{-6}}_{\tilde\psi\psi^3}
\underbrace{r^{-4}}_{\delta a\,\delta c}
\left(\frac{v}{r}\right)^n.
\end{equation*}

Recall that to obtain the witness we need to average this expression over $b$ with weights proportional to $P_0(b)^2$, while for the defect we first take its absolute value. Under a
$180^\circ$ rotation, $\delta\mathcal S^{(1)}$ changes sign while $\delta\mathcal S^{(2)}$ remains invariant. Thus the contribution linear in $v$ cancels in the witness but survives in
the defect. Assuming that averaging over $b$ introduces no additional powers of $r$, we obtain to leading order in $\epsilon$
\begin{equation}
\tilde I_{\mathrm{defect}}\sim \frac{\epsilon}{r^4}\frac{|v|}{r},
\qquad I_{\mathrm{witness}}\sim \frac{\epsilon}{r^4}\left(\frac{v}{r}\right)^2 .
\label{eq:toom-strip-scaling}
\end{equation}

Unlike in 1d DP, we expect these power laws to be cutoff-suppressed, as already argued for CMI in Ref.~\cite{chen_grover_cutoff}. Indeed, while the factor of $r^{-4}$ in Eq.~\eqref{eq:toom-strip-scaling} arises because $A$ and $C$ are single spins, the additional powers of $v/r$ arise from the irrelevance of the perturbation. 

The above estimate of the scaling exponents is applicable only close to $d=4$. Further, our numerical simulations are in a quasi-1d geometry since we keep the circumference
of the cylinder fixed at $L_y=6$ as we increase $r$, while the above calculation assumes a fixed aspect ratio. Nevertheless, the cancellation of the term linear in $v$ in
the witness follows simply from symmetry and holds in any dimension. In this regard, the strong cancellations observed in our Monte Carlo simulations of Toom's model are at least qualitatively
consistent with the above calculation, but the cylinder is too narrow to extract any meaningful critical exponents.

\endgroup

\section{Discussion}
\label{sec:discussion}

Throughout this work we focussed exclusively on classical probability distributions. A basic question is: can we generalize our conditional correlators to quantum systems? Recall that in Eq.~\eqref{eq:pair} we only keep pairs of snapshots that agree in region $B$. Equivalently, we can consider all pairs of snapshots and assign each pair a weight $\delta_{b_1,b_2}$. This weight is precisely the diagonal matrix element of the operator $\mathrm{SWAP}_B$ that exchanges the spins in region $B$ between two copies of
the system, i.e., $\langle b_1,b_2|\mathrm{SWAP}_B|b_1,b_2\rangle=\delta_{b_1,b_2}$. This suggests the following generalization of Eq.~\eqref{eq:pair} to an arbitrary density matrix $\rho_{ABC}$:
\begin{equation}
 I_{\mathrm{witness}}=
 \frac{\big\langle \mathrm{SWAP}_B\,\Pi_{A_1}
       (\Pi_{C_1}-\Pi_{C_2})\big\rangle}
      {\langle \mathrm{SWAP}_B\rangle}.
 \label{eq:quantum-witness}
\end{equation}
Here the expectation values are taken in two independent copies of $\rho_{ABC}$, and $\Pi_{A_1}$ projects the spin at $A$ in the first copy onto spin up, and similarly for $\Pi_{C_1}$ and $\Pi_{C_2}$.

Remarkably, this witness vanishes whenever the quantum CMI vanishes. To see this, let us first consider a simple example where $B$ consists of two parts $B_L$ and $B_R$, and $\rho_{ABC}=\rho_{AB_L}\otimes\rho_{B_RC}$. Since the two copies of $B_RC$ are independent of $AB_L$, we can exchange $B_RC$ between the two copies without changing the state. This leaves $\mathrm{SWAP}_B$ and $\Pi_{A_1}$ unchanged but interchanges $\Pi_{C_1}$ and $\Pi_{C_2}$. Thus the numerator of Eq.~\eqref{eq:quantum-witness} must vanish. As shown in Ref.~\cite{hayden2004structure}, the most general state with vanishing quantum CMI is a \textit{mixture} of precisely such product states, each supported on a different orthogonal sector of the Hilbert space of $B$. If the two copies belong to different sectors, swapping $B$ anyway gives zero overlap, while within each sector the preceding argument applies. Of course, just as in the classical case, the converse need not hold, and even the length scales associated with the decay of the witness and quantum CMI can be quite different.

One appealing feature of Eq.~\eqref{eq:quantum-witness} is that we can use the quantum Monte Carlo methods that have been developed to calculate the second R\'enyi entropy~\cite{Hastings10}. In fact, by simulating two copies with the spins in $B$ exchanged at the imaginary-time boundary, we automatically include the denominator $\langle\mathrm{SWAP}_B\rangle=\operatorname{tr}(\rho_B^2)$ in the normalization of the Monte Carlo weights. In the absence of a sign problem, we thus only need to measure the difference of two spin correlations, one within the same copy and the other between the two copies.

 There has been considerable recent interest~\cite{li2025chiral,kim2026extendible} in relaxing the assumption of exactly vanishing CMI in the entanglement bootstrap
program~\cite{shi2020fusion,shi2020verlinde,shi2021bootstrap}, particularly in view of its incompatibility with chiral topological order~\cite{li2025strict}. Motivated by the example in
Sec.~\ref{sec:renewal}, one may ask whether there exist ground states of gapped local Hamiltonians for which CMI is short-ranged while the Markov witness in Eq.~\eqref{eq:quantum-witness} is long-ranged. 

Returning to classical systems, one may wonder whether some additional structure in the steady state would allow us to estimate CMI itself from considerably fewer snapshots. Suppose, for instance, that the ``effective Hamiltonian'' $-\log P(a,b,c)$ is $k$-local but not necessarily geometrically local, thereby allowing non-zero CMI. Let us again take $A$ and $C$ to be single spins. Once we specify the spins in $B$, we have
\begin{equation}
 P(a,c\mid b)\propto \exp[a h_A(b)+c h_C(b)+ac J(b)].
 \label{eq:few-body}
\end{equation}
It follows from Eq.~\eqref{eq:few-body} that
\begin{equation*}
 \frac{P(1,1\mid b)P(-1,-1\mid b)}{P(1,-1\mid b)P(-1,1\mid b)}=e^{4J(b)}.
\end{equation*}
Thus, for pairwise interactions, where $J(b)$ is independent of $b$, all configurations of $B$ contribute with the same sign to the witness! In contrast, a three-spin interaction $-J ac b_i$ contributes $J b_i$ to $J(b)$, which can thus change sign as we vary $b$.

The key observation is that $h_A(b)$ and $h_C(b)$ are polynomials of degree at most $k-1$ in the spins in $B$, while $J(b)$ has degree at most $k-2$. Much as in the inverse Ising problem~\cite{klivans2017learning,vuffray2021efficient}, we can fit these $O(|B|^{k-1})$ coefficients by maximizing the likelihood of the observed $a$ and $c$ given $b$. For each $b$ in a fresh set of snapshots, we can then calculate $I(A:C\mid B=b)$ from the four probabilities in Eq.~\eqref{eq:few-body} and simply average over these snapshots to estimate $I(A:C\mid B)$. Thus we never need two snapshots to agree in $B$! For fixed $k$, polynomially many independent snapshots suffice for fixed additive accuracy if the sum of the magnitudes of the couplings involving $A$ or $C$ stays bounded. Of course, even if the full system has only pairwise interactions, summing over spins outside $ABC$ can generate interactions involving arbitrarily many spins.  However, since the number of snapshots required grows only polynomially with $|B|$ for fixed $k$, we can simply take $ABC$ to be the entire system, something which was computationally prohibitive for the collision diagnostics studied in this work.  

\emph{Note added.} During the completion of this work, I learned that Immanuel Bloch and collaborators have independently exploited the birthday paradox to estimate the second R\'enyi CMI from their experimental snapshots. 

We would also like to draw attention to parallel work by Wang, Lloyd, Gopalakrishnan, and Garratt (to appear in the same arXiv listing), who introduce a symmetry-resolved CMI and develop a new Monte Carlo method for calculating conditional correlations in classical stochastic processes by sampling spacetime trajectories.

\begin{acknowledgments}
T.G. is supported by the National Science Foundation under Grant No.~DMR-2521369. We thank Yu-Hsueh Chen for helpful discussions and collaborations on related topics, and Tim Hsieh for useful comments on the draft.
\end{acknowledgments}

\textbf{AI usage statement:} The main ideas in this work (namely, constructing $I_{\textrm{witness}}$ and $I_{\textrm{defect}}$ and realizing that the witness offers a birthday paradox advantage) were developed  in the distant past (December 2025) without using any AI. As the project progressed, various versions of Codex (5.1 to 5.6) were used for assistance with the Monte Carlo simulations. ChatGPT Astra was used for assistance in the construction of the toy model, proofs of the theorems in Section III and Appendices, and useful discussion related to the collision transition in Ref.~\cite{harada_kawashima2019}.

\appendix
\makeatletter
\addtocontents{toc}{\string\let\string\l@subsection\string\@gobbletwo}
\makeatother

\section{\textcolor{DPrevision}{Sample complexity of the Markov witness}}
\label{app:samples}

\textcolor{DPrevision}{For $K$ equally likely configurations of $B$, we need of order $\sqrt K$ snapshots to find two that agree in $B$. Here we show that order $\sqrt K$ independent snapshots also suffice to estimate the Markov witness to fixed additive accuracy.}

Let us first recall that we estimate the Markov witness from $N$ independent snapshots using the ratio $(\sum_b\Delta_b)/Z_2$ [Eq.~\eqref{eq:counts}]. For concreteness, let the configurations of $ABC$ in the first two snapshots be $(a_1,b_1,c_1)$ and $(a_2,b_2,c_2)$. If $b_1\ne b_2$, we add nothing to either sum. If $b_1=b_2$, we add one to $Z_2$ and use the following rule for the numerator $\sum_b\Delta_b$: we add one if $a_1=c_1=1$ and subtract one if $a_1=c_2=1$. If both conditions hold, the two contributions cancel.

We repeat this comparison for all $N(N-1)$ ordered pairs of distinct snapshots, since it matters whether we compare $a_1$ with $c_2$ or $a_2$ with $c_1$. Let $\langle\cdot\rangle$ denote an average over repetitions of the experiment, each time drawing $N$ new snapshots from the same distribution. Since the probability of agreement in $B$ is $P_2(B)=\sum_b P(b)^2$, we have $\langle Z_2\rangle=N(N-1)P_2(B)$. For a pair of snapshots that agree in $B$, the difference between the probabilities of adding and subtracting one is precisely $I_{\mathrm{witness}}$ [Eq.~\eqref{eq:pair}]. Thus $\langle\sum_b\Delta_b\rangle=\langle Z_2\rangle I_{\mathrm{witness}}$.

Let us now calculate the fluctuations in $Z_2$ and
$\Delta=\sum_b\Delta_b$. Recall that
$Z_2=\sum_{i\neq j}X_{ij}$ and
$\Delta=\sum_{i\neq j}Y_{ij}$, where
$X_{ij}=\delta_{b_i,b_j}$ and
$Y_{ij}=X_{ij}\delta_{a_i,1}(\delta_{c_i,1}-\delta_{c_j,1})$
are the contributions of the ordered pair of snapshots
$(i,j)$ to $Z_2$ and $\Delta$, respectively.

Since all ordered pairs of distinct snapshots are
statistically equivalent,
\begin{align*}
\operatorname{Var}(Z_2)
&=N(N-1)\sum_{k\neq l}
\operatorname{Cov}(X_{12},X_{kl})\\
&=N(N-1)\big[2\operatorname{Var}(X_{12})\\
&\qquad+4(N-2)\operatorname{Cov}(X_{12},X_{13})\big],
\end{align*}
where we used $X_{12}=X_{21}$ and the independence of
comparisons involving four distinct snapshots.
Now $\operatorname{Var}(X_{12})\leq\langle X_{12}\rangle
=P_2(B)$ and
$\operatorname{Cov}(X_{12},X_{13})\leq
\langle X_{12}X_{13}\rangle=\sum_b P(b)^3$.
Dividing by $\langle Z_2\rangle^2$ and omitting numerical
factors gives
\begin{equation}
\frac{\operatorname{Var}(Z_2)}{\langle Z_2\rangle^2}
\lesssim \frac{1}{N^2P_2(B)}
+\frac{\sum_bP(b)^3}{NP_2(B)^2}.
\label{eq:pair-variance}
\end{equation}
Precisely the same bound holds for
$\operatorname{Var}(\Delta)/\langle Z_2\rangle^2$.
Indeed, since $|Y_{ij}|\leq X_{ij}$ and all $Y_{ij}$ have the same mean, $\operatorname{Cov}(Y_{12},Y_{kl})=\langle Y_{12}Y_{kl}\rangle-\langle Y_{12}\rangle^2\leq\langle X_{12}X_{kl}\rangle$, while the covariance vanishes whenever all four indices are distinct.

To see why this suffices to estimate the witness, let
$\delta\Delta=\Delta-\langle\Delta\rangle$ and
$\delta Z_2=Z_2-\langle Z_2\rangle$. Since $\langle\Delta\rangle=I_{\mathrm{witness}}\langle Z_2\rangle$, we have $\Delta/Z_2-I_{\mathrm{witness}}=(\delta\Delta-I_{\mathrm{witness}}\delta Z_2)/Z_2$.
Thus, by Chebyshev's inequality, it suffices to make both $\operatorname{Var}(\Delta)$ and $\operatorname{Var}(Z_2)$ small compared with $\langle Z_2\rangle^2$.

For $K$ equally probable configurations of $B$,
$P_2(B)=1/K$ and $\sum_bP(b)^3=1/K^2$, so the right
hand side of Eq.~\eqref{eq:pair-variance} is
$K/N^2+1/N$. This can be made arbitrarily small by
taking $N$ to be a sufficiently large multiple of
$\sqrt K$. More generally, since $P(b)\leq\sqrt{P_2(B)}$
for every $b$, we have $\sum_bP(b)^3\leq P_2(B)^{3/2}$.
Substituting in Eq.~\eqref{eq:pair-variance}, we see
that $O(1/\sqrt{P_2(B)})=O(e^{S_2(B)/2})$ independent
snapshots suffice to estimate the Markov witness to
fixed additive accuracy.

\section{Uniformly local Gibbs approximations imply exponential decay of the witness and defect}
\label{app:local-approximation}
Let $P_N$ denote the $N$-site marginal of a translation-invariant
distribution $P$ on an infinite chain. Suppose there exist constants
$J,\xi>0$ such that for every $\epsilon>0$, we can find a Hamiltonian
$H_\epsilon$ satisfying the locality bound in Eq.~\eqref{eq:deflocalH}
with these same constants, whose Gibbs distribution $Q_{\epsilon,N}$
on $N$ sites satisfies
$\lim_{N\to\infty}D(P_N\Vert Q_{\epsilon,N})/N<\epsilon$.
Choosing successively smaller $\epsilon$ and correspondingly larger
$N$, we thus obtain a sequence of Gibbs distributions $Q_N$ on
increasingly long chains satisfying $D(P_N\Vert Q_N)=o(N)$,
while keeping $J$ and $\xi$ fixed. We can assume open boundaries
since the interactions across the periodic boundary have total
norm $O(1)$, so removing them changes the relative entropy by
at most $O(1)$.

Let $R_i=(x_{i+1},\ldots,x_N)$ denote the spins to the right
of site $i$, and define $p_{i,N}(R_i)=P_N(x_i=1\mid R_i)$
and $q_{i,N}(R_i)=Q_N(x_i=1\mid R_i)$. Using the factorization
$P_N(x_1,\ldots,x_N)=\prod_{i=1}^N P_N(x_i\mid R_i)$ and
similarly for $Q_N$, the chain rule for relative entropy
and Pinsker's inequality give
\begin{align*}
D(P_N\Vert Q_N)
&=\sum_{i=1}^N\sum_{R_i}P_N(R_i)
D\big(P_N(x_i\mid R_i)\Vert Q_N(x_i\mid R_i)\big)\\
&\geq 2\sum_{i=1}^N\sum_{R_i}P_N(R_i)
[p_{i,N}(R_i)-q_{i,N}(R_i)]^2.
\end{align*}
Since $D(P_N\Vert Q_N)=o(N)$, for any fixed $r$ we can
choose $i\leq N-r$ such that the mean-square error
$\sum_{R_i}P_N(R_i)[p_{i,N}(R_i)-q_{i,N}(R_i)]^2=o(1)$.

Let $A$ and $C$ be sites $i$ and $i+r$, respectively, $B$
the intervening spins, and $D$ all spins to the right of $C$,
so that $R_i=(b,c,d)$. For any fixed $b,c$ with $P(b,c)>0$,
retaining just this configuration in the above sum gives
\begin{equation*}
\sum_d P_N(d\mid b,c)
[p_{i,N}(b,c,d)-q_{i,N}(b,c,d)]^2
\leq \frac{o(1)}{P(b,c)}.
\end{equation*}
By translation invariance, $P(b,c)$ is independent of $i,N$.
Thus, however small $P(b,c)$ may be, the right-hand side
vanishes as $N\to\infty$. By the Cauchy--Schwarz inequality,
\begin{align*}
P(a=1\mid b,c)
&=\sum_d P_N(d\mid b,c)\,p_{i,N}(b,c,d)\\
&=\sum_d P_N(d\mid b,c)\,q_{i,N}(b,c,d)+o(1).
\end{align*}

Whenever both values of $c$ are possible given $b$, the preceding
equation implies
\begin{multline*}
|P(a=1\mid b,c=1)-P(a=1\mid b,c=-1)|\\
\leq\max_{d,d'}|q_{i,N}(b,1,d)-q_{i,N}(b,-1,d')|+o(1),
\end{multline*}
since the difference of the two averages is an average of
pairwise differences with weights
$P_N(d\mid b,c=1)P_N(d'\mid b,c=-1)$.
Writing $Q_N=e^{-K_N}/Z_N$, where $K_N=\sum_X k_{X,N}$,
and denoting configurations of the spins to the left of $i$
by $l$, let $K_{st}(l,d)=K_N(l,s,b,t,d)$ for $s,t=\pm1$.
Then
\begin{align*}
&\max_{d,d'}|q_{i,N}(b,1,d)-q_{i,N}(b,-1,d')|\\
&\leq\frac14\max_{d,d'}
\left|\log\frac{
	\sum_{l,l'}e^{-K_{++}(l,d)-K_{--}(l',d')}
}{
	\sum_{l,l'}e^{-K_{+-}(l,d')-K_{-+}(l',d)}
}\right|\\
&\leq\frac14\max_{d,d',l,l'}
\left|\begin{aligned}
&K_{++}(l,d)-K_{+-}(l,d')\\
&-K_{-+}(l',d)+K_{--}(l',d')
\end{aligned}\right|\\
&\leq\sum_{\substack{X\cap[1,i]\neq\varnothing\\
		X\cap[i+r,N]\neq\varnothing}}\|k_{X,N}\|_\infty\\
&\leq\sum_{j=1}^{i}\sum_{k=i+r}^{N}Je^{-(k-j)/\xi}
\leq\frac{Je^{-r/\xi}}{(1-e^{-1/\xi})^2}\equiv\delta_r.
\end{align*}
The first inequality follows from the bound on the derivative
of $1/(1+e^x)$ used in Eq.~\eqref{eq:fixed-b-flip-bound},
and the second from
$|\log(\sum_s e^{u_s}/\sum_s e^{v_s})|
\leq\max_s|u_s-v_s|$.
The third follows since all interactions that do not intersect
both $[1,i]$ and $[i+r,N]$ cancel identically.
Finally, we used Eq.~\eqref{eq:deflocalH}.

Taking $N\to\infty$ therefore gives
$|P(a=1\mid b,c=1)-P(a=1\mid b,c=-1)|\leq\delta_r$.
If only one value of $c$ is possible, the conditional
correlation vanishes. Thus, as in the proof of
Theorem~\ref{thm:locality}, we obtain
$|I_{\rm witness}|\leq\widetilde I_{\rm defect}
\leq\delta_r/4$, completing the proof.

\section{\textcolor{DPrevision}{Proof of Theorem~\ref{thm:square}}}
\label{app:proof-square}

\begingroup
\color{DPrevision}
Recall that $Q(a,b,c)=P(a,b,c)^2/P_2(ABC)$. For each $b$ with $Q(b)>0$, let $M_b$ be the $2\times 2$ matrix with entries $(M_b)_{ac}=\sqrt{Q(a,c\mid b)}$. Using $P(a,b,c)=\sqrt{P_2(ABC)Q(b)}\,(M_b)_{ac}$, one may verify that
\begin{equation*}
 P(1,b,1)P(b)-P(1,b)P(b,1)=P_2(ABC)\,Q(b)\det M_b.
\end{equation*}
Substituting in Eq.~\eqref{eq:dabs}, we obtain
\begin{equation}
 \tilde I_{\mathrm{defect}}[P]=\frac{P_2(ABC)}{P_2(B)}
 \sum_b Q(b)|\det M_b|.
 \label{eq:defect-determinant}
\end{equation}
The prefactor is simply the probability that two snapshots agree in $A$ and $C$ given that they agree in $B$. Since there are only four choices for $a,c$, it lies between $1/4$ and $1$.

It remains to relate $|\det M_b|$ to the mutual information
$I_b$ between $A$ and $C$ at fixed $b$. Although our problem
is entirely classical, it is useful to think of $M_b$ as the
wavefunction of two spins,
\begin{equation*}
|\psi_b\rangle=\sum_{a,c}\sqrt{q_{ac}}\,|a,c\rangle,
\qquad q_{ac}=Q(a,c\mid b).
\end{equation*}
The singular values $s_1\geq s_2$ of $M_b$ are simply the
Schmidt coefficients of $|\psi_b\rangle$. Thus $|\det M_b|$
is the product of the two Schmidt coefficients, while $I_b$
is the mutual information between the outcomes of measuring
the two spins in the $z$ basis~\footnote{In fact, measuring $B$ in the spin basis in the state $\sum_{a,b,c}\sqrt{Q(a,b,c)}\,|abc\rangle$ leaves $A$ and $C$ in precisely the state $|\psi_b\rangle$ with probability $Q(b)$. Since the concurrence of $|\psi_b\rangle$ is $2|\det M_b|$, the sum in Eq.~\eqref{eq:defect-determinant} is half the measurement-induced concurrence~\cite{lin2023probing}.}.

Suppose we first measure the spin at $C$. How much can we
learn about the outcome $c$ by measuring the spin at $A$?
Each outcome at $C$ leaves the spin at $A$ in a pure state,
and averaging over $c$ gives us the reduced density matrix
$\rho_A$ of $|\psi_b\rangle$. Thus, by the Holevo bound,
$I_b\leq S_1(\rho_A)$.

Let us now obtain a lower bound on $I_b$ in terms of
the largest Schmidt coefficient $s_1$. Denoting the
marginals of $q_{ac}$ by $q_a$ and $q_c$ and using
Jensen's inequality, we obtain

\begin{align*}
e^{-I_b/2}
&=\exp\left[\sum_{a,c:\,q_{ac}>0}q_{ac}\log
\sqrt{\frac{q_aq_c}{q_{ac}}}\right]\\
&\leq\sum_{a,c}\sqrt{q_{ac}q_aq_c}\leq s_1.
\end{align*}
To see the last inequality, note that the sum is simply the
overlap of $|\psi_b\rangle$ with the product state whose
amplitudes are $\sqrt{q_aq_c}$. The largest possible overlap
of $|\psi_b\rangle$ with \emph{any} product state is $s_1$.

Recalling that $s_1^2+s_2^2=1$ and that the R\'enyi
entropies are nonincreasing functions of $n$, we thus have
\begin{align*}
I_b&\geq -\log s_1^2
\geq s_2^2\geq|\det M_b|^2,\\
I_b&\leq S_{1/2}(\rho_A)=2\log(s_1+s_2)\\
&=\log(1+2|\det M_b|)\leq 2|\det M_b|.
\end{align*}

Finally, since $I_Q=\sum_b Q(b)I_b$ and the mean square is at least the square of the mean, we obtain
\begin{equation*}
 \Big(\sum_b Q(b)|\det M_b|\Big)^2
 \le I_Q\le 2\sum_b Q(b)|\det M_b|.
\end{equation*}
Equation~\eqref{eq:defect-square} now follows from Eq.~\eqref{eq:defect-determinant}.
\par
\endgroup

\section{Analytical results on collisions in 1d directed percolation}
\label{app:dp-parity}

{\color{DPrevision}
As we saw in Sec.~\ref{sec:dp1}, close to the absorbing transition almost the entire signal in the Markov witness and defect comes from pairs of snapshots in which all sites in $B$ are inactive. Here we would like to understand why this happens and what it implies for the witness, the defect and the second R\'enyi CMI.
\par}

 We will use the following notation throughout this appendix. Consider snapshots in which activity is confined to the even sites. $E_n$ will denote the probability that sites $2,4,\ldots,2n$ are all inactive, and $C_n$ the probability that two independent snapshots agree on these sites. Thus, of all pairs that agree, the fraction for which the interval is empty is $E_n^2/C_n$. By symmetry, we obtain the same $E_n$ and $C_n$ if activity is confined to the odd sites and we consider $n$ consecutive sites on the odd sublattice instead.

\subsection{Exponential decay of empty-interval probabilities}
\label{app:dp-empty}

\newtheorem{lemma}{Lemma}

\begingroup
\color{DPrevision}
To calculate the contribution of an empty $B$ to the witness in Eq.~\eqref{eq:dp-witness-intervals}, we need to know how $E_n$ changes upon adding one site.

\begin{lemma}\label{lem:dp-empty}
In the active steady state on the infinite chain ($0<p<p_c$), suppose $n$ consecutive sites on the surviving sublattice are inactive. The probability $E_{n+1}/E_n$ that the next site on this sublattice is also inactive can only increase with $n$ and approaches $e^{-\sigma}$ with $0<\sigma<\infty$.
\end{lemma}

\noindent\emph{Proof.} We start with one sublattice fully active in the distant past. At each step we independently declare each site open with probability $1-p$ and closed otherwise. An open site is active if either of its neighbors was active at the preceding step.

To use a result on directed bond percolation~\cite{vandenberg2006conditional}, let us write the update of site $i$ in two steps. We first set $x_i=\max\{\sigma_{i-1}(t),\sigma_{i+1}(t)\}$ and then set $\sigma_i(t+1)=x_i$ if the site is open and $-1$ otherwise. Thus the two bonds connecting the neighboring spins to $x_i$ are always open, while the bond connecting $x_i$ to $\sigma_i(t+1)$ is open with probability $1-p$. Finally, we connect all initially active sites to a common source by bonds that are always open. A site is then active if and only if there is an open path from the source to that site.

Following Ref.~\cite{vandenberg2006conditional}, the probability that a given set of sites is empty can only increase as we condition on more sites being inactive. For instance, given that sites $2,4,\ldots,2n-2$ are inactive, the probability that site $2n$ is inactive is $E_n/E_{n-1}$. If we further require site $0$ to be inactive, this probability becomes $E_{n+1}/E_n\geq E_n/E_{n-1}$. The ratios thus increase to a limit which is at least $E_1\geq p$, since a closed site is always inactive.

To see why this limit is strictly less than one for $0<p<p_c$, let us trace the paths backwards in time. Suppose $m$ of the $n$ sites are open. The interval is empty if none of these $m$ sites is connected to the distant past. Tracing the paths backwards from these $m$ sites amounts to starting the same DP process with $m$ active sites. Using Theorem~4.3 from Ref.~\cite{hartarsky_szabo}, the probability that this activity dies out is at most $e^{-\epsilon m}$ for some $\epsilon>0$. Averaging over the binomial distribution of $m$ gives
\begin{equation*}
 E_n\leq \langle e^{-\epsilon m}\rangle
 =[p+(1-p)e^{-\epsilon}]^n.
\end{equation*}
Since $E_n^{1/n}$ is the geometric mean of the first $n$ ratios ($E_0=1$), it has the same limit as $E_{n+1}/E_n$, which is therefore at most $p+(1-p)e^{-\epsilon}<1$.
\par
\endgroup

\subsection{Dominance of empty configurations near the absorbing transition}
\label{app:dp-dominance}

\begingroup
\color{DPrevision}
\begin{theorem}\label{thm:dp-dominance}
Suppose two independent snapshots of the active steady state on the infinite chain agree throughout an interval $B$. The probability $P(B{=}0)^2/P_2(B)$ that $B$ is empty then tends to one as $p\uparrow p_c$, uniformly in the length of $B$.
\end{theorem}

For any fixed $B$ this follows simply because the density $\rho$ of active sites on the surviving sublattice vanishes at $p_c$. What is perhaps surprising is that we can take the length of $B$ to infinity \emph{first}, in which case an empty $B$ is exponentially rare in a single snapshot (Lemma~\ref{lem:dp-empty}).

\noindent\emph{Proof.} If different sublattices survive in the two snapshots, agreement requires $B$ to be empty. Suppose then that the same sublattice survives in both and has $n$ sites in $B$. Let $P_n(S)$ be the probability that the active sites in $B$ are precisely those in $S$. Dividing the probability of a nonempty collision by that of an empty one, our goal is to show that
\begin{equation*}
 \frac{C_n}{E_n^2}-1=\sum_{S\ne\varnothing} R_n(S)^2\to0,
 \qquad R_n(S)=\frac{P_n(S)}{E_n}.
\end{equation*}
Even if each term is small, there are $2^n-1$ terms in this sum. We will bound one factor of $R_n(S)$ and use the dynamics to sum the other.

Suppose $S$ contains $k$ sites. Then $R_n(S)$ is simply the ratio of the probabilities that all $k$ are active or all $k$ are inactive, given that the rest of the interval is empty. Since opening a site can only favor activity, conditioning on the rest of the interval being empty makes the former event less likely and the latter more likely~\cite{harris1960lower}. Thus
\begin{equation*}
 R_n(S)\leq\frac{\Pr(\text{all sites in }S\text{ active})}
 {\Pr(\text{all sites in }S\text{ inactive})}
 \leq\frac{\rho(1-p)^{k-1}}{(1-\rho)^k}.
\end{equation*}
For the numerator we required one specified site to be active and the other $k-1$ sites merely to be open in the last update, independently of the first. For the denominator we again used Ref.~\cite{harris1960lower}: the probability that all $k$ sites are inactive is at least the product of the individual probabilities.

Thus, to bound the sum of squares we need to sum $R_n(S)$ with a weight $[(1-p)/(1-\rho)]^{|S|}$. Such a sum arises naturally if we ask how likely it is that \emph{all} the activity in the interval dies out. Let $q_t$ be the probability of extinction by time $t$ starting from one active site. Starting from the set $S$, the probability that none of these sites has surviving descendants at time $t$ is at least $q_t^{|S|}$, since closing sites favors extinction for each of them~\cite{harris1960lower}.

For the interval to be empty at time $t$ it now suffices to prevent activity from entering from outside. This is particularly simple if we shift the interval one site to the left at every step. For instance, in going from sites $2,4,\ldots,2n$ to $1,3,\ldots,2n-1$, only site $1$ can receive activity from outside. Closing the leftmost site at every step costs a factor of $p^t$ and can only favor extinction. Averaging over $S$ and using stationarity gives
\begin{equation}
 E_n\geq p^t\sum_S q_t^{|S|}P_n(S),\quad
 \sum_S q_t^{|S|}R_n(S)\leq p^{-t}.
 \label{eq:dp-weighted-sum}
\end{equation}

At $p_c$, activity starting from a single site dies out with probability one~\cite{hartarsky_szabo}, so $q_t\to1$ as $t\to\infty$. Let us choose $t$ large enough that $q_t>1-p_c$. By continuity of $q_t$ at fixed $t$, and since $\rho\to0$, we then have $(1-p)/(1-\rho)<q_t$ throughout a finite interval just below $p_c$. Writing $R_n(S)^2=[R_n(S)/q_t^{|S|}]\,q_t^{|S|}R_n(S)$, we can now bound the first factor and sum the second using Eq.~\eqref{eq:dp-weighted-sum}. For $k\geq1$,
\begin{align}
 \sum_{|S|\geq k} R_n(S)^2
 &\leq\frac{\rho}{1-p}
 \left[\frac{1-p}{(1-\rho)q_t}\right]^k
 \sum_S q_t^{|S|}R_n(S)\nonumber\\
 &\leq\frac{\rho}{(1-p)p^t}
 \left[\frac{1-p}{(1-\rho)q_t}\right]^k.
 \label{eq:dp-many-active}
\end{align}
For $k=1$ the left-hand side is precisely $C_n/E_n^2-1$. Since the bound vanishes with $\rho$ at fixed $t$ and is independent of $n$, $E_n^2/C_n\to1$ uniformly in $n$.

Let us estimate how far below $p_c$ this argument applies. Tracing paths backwards as in Appendix~\ref{app:dp-empty} gives $\rho=(1-p)(1-q_\infty)$~\cite{katori2000survival}. Since $q_t$ increases to $q_\infty$, it suffices that $(1-p)/(1-\rho)<q_\infty=1-\rho/(1-p)$, i.e., $\rho\lesssim0.132$ near $p_c$. Using $1-q_\infty\simeq1.425(1-p/p_c)^{0.2763}$~\cite{jensen1995series}, we thus estimate \textcolor{DPcollision}{$p_c-p_f\gtrsim1.9\times10^{-4}$}.
\par
\endgroup

\subsection{\textcolor{DPrevision}{Equality of the witness and defect at large distances}}
\label{app:dp-ends}

\begingroup
\color{DPrevision}
\begin{theorem}\label{thm:dp-ends}
Let $A$ and $C$ be two even sites on the infinite chain, with either sublattice equally likely to survive. Throughout a finite interval in the active phase immediately below $p_c$, $I_{\mathrm{witness}}$ and $\tilde I_{\mathrm{defect}}$ approach the same strictly positive value as the distance between $A$ and $C$ tends to infinity. To obtain this limiting value, it suffices to retain only the empty configuration of $B$ in the numerators of both measures, while counting all collisions in the common denominator $P_2(B)$.
\end{theorem}

\noindent\emph{Proof.} Let us fix $0<p<p_c$ such that $(1-p)/(1-\rho)<q_\infty$. As we saw in Appendix~\ref{app:dp-dominance}, we can then choose a finite $t$ for which Eq.~\eqref{eq:dp-many-active} holds. We first show that all nonempty configurations of $B$ together give a vanishing contribution to the defect:
\begin{equation}
 \frac{\sum_{b\ne 0}|P(1,b,1)P(b)-P(1,b)P(b,1)|}{P_2(B)}
 \longrightarrow 0.
 \label{eq:dp-nonempty-defect}
\end{equation}
This also bounds the magnitude of their contribution to the witness. By Eq.~\eqref{eq:dcoll}, we need to know how often each $b$ occurs among collisions and how strongly $A$ and $C$ are correlated given $b$.

For $n$ sites of the surviving sublattice, the fraction of collisions with active sites precisely at $S$ is $P_n(S)^2/C_n\leq R_n(S)^2$. Thus Eq.~\eqref{eq:dp-many-active} already tells us that collisions with many active sites are exponentially unlikely. Interestingly, the few active sites that remain are typically close to the ends of the interval. To see this, consider first a single active site $i$, at least $\ell$ sites from either end. Recall that $R_n(\{i\})$ is the ratio of the probabilities that $i$ is active or inactive given that all other sites in the interval are inactive. If we require inactivity only within a shorter interval of length $\ell$ containing $i$, the ratio can only increase (Appendix~\ref{app:dp-empty}). Since $i$ can occupy any of the $\ell$ positions in the shorter interval, we have $R_n(\{i\})\leq R_\ell(\{j\})$ for every $j=1,\ldots,\ell$. Averaging over $j$ and retaining just the single-site terms in Eq.~\eqref{eq:dp-weighted-sum} gives
\begin{equation}
 R_n(\{i\})\leq\frac{1}{\ell}\sum_{j=1}^\ell R_\ell(\{j\})
 \leq\frac{p^{-t}}{\ell q_t}.
 \label{eq:dp-single-site}
\end{equation}
If $k$ sites including $i$ are active, we can change the last update at the other $k-1$ sites from open to closed, leaving only $i$ active. Comparing the probabilities of these updates gives $R_n(S)\leq[(1-p)/p]^{k-1}R_n(\{i\})$. Thus, at fixed $k$, each $R_n(S)$ with an active site this far inside the interval is at most of order $1/\ell$, while their sum is bounded by $p^{-t}/q_t^k$ by Eq.~\eqref{eq:dp-weighted-sum}. Their sum of \emph{squares}, which is what matters for collisions, therefore vanishes as $\ell$ increases, irrespective of $n$.

We can thus restrict activity to the first and last $\ell$ sites with arbitrarily small error. Let us show that these two ends become independent given that the intervening $m=n-2\ell$ sites are empty. For instance, the probability that both ends are empty, divided by the product of the probabilities that each is empty, is
\begin{equation*}
 \frac{E_{m+2\ell}/E_m}{(E_{m+\ell}/E_m)^2}
 \longrightarrow 1 \qquad (m\to\infty),
\end{equation*}
since $\ell$ is fixed and $E_{m+1}/E_m\to e^{-\sigma}$. The corresponding ratio for any subset of sites on the left and any subset on the right lies between one and the above ratio. Indeed, by Appendix~\ref{app:dp-empty} the ratio can only increase as we enlarge either subset. This establishes independence for arbitrary configurations of the two ends, since requiring a site to be active simply amounts to subtracting the case in which it is inactive.

Let us now include $A$ and $C$ in the two ends. If $B$ contains even one active site, we know which sublattice survives. If the odd sublattice survives, both $A$ and $C$ are inactive. If the even sublattice survives, the two ends become independent given the empty middle. Specifying the remaining spins of $B$ separately at each end therefore leaves $A$ and $C$ independent as well. Thus for fixed $\ell$ the finitely many nonempty configurations confined to the ends give a vanishing contribution to Eq.~\eqref{eq:dp-nonempty-defect}: either their fraction of collisions vanishes or the conditional correlation does. All other nonempty configurations contribute at most $1/4$ times their fraction of collisions, since the difference in square brackets in Eq.~\eqref{eq:dcoll} is bounded by $1/4$ in magnitude. We can make this fraction arbitrarily small by increasing $\ell$.

It remains to show that an empty $B$ accounts for a strictly positive fraction of collisions as $r\to\infty$. Let us first consider the surviving sublattice. We just saw that in $C_n/E_n^2=\sum_S R_n(S)^2$ we can restrict activity to the first and last $\ell$ sites with arbitrarily small error. For fixed $\ell$, the probability that any specified sites at one end are inactive, given that the middle is empty, increases with $m$ and hence has a limit. Since the two ends become independent, the probability of any configuration of the ends given an empty middle also has a limit. For activity confined to the ends this probability is $P_n(S)/E_m$. Dividing by $E_n/E_m\to e^{-2\ell\sigma}$ shows that each of the finitely many terms $R_n(S)^2$ in the restricted sum has a limit. Thus $C_n/E_n^2$ has a finite limit, i.e., $f=\lim_{n\to\infty}E_n^2/C_n>0$.

Interestingly, although $f\to1$ as $p\uparrow p_c$ (Theorem~\ref{thm:dp-dominance}), the fraction $E_n^2/C_n$ remains bounded away from unity at any fixed $0<p<p_c$, even as
$n\to\infty$. Indeed, the probability that only the leftmost site of the interval is active is simply $E_{n-1}-E_n$, and similarly for the rightmost site. Thus
\begin{equation*}
 \frac{C_n-E_n^2}{E_n^2}\geq 2\left(\frac{E_{n-1}}{E_n}-1\right)^2\to 2(e^\sigma-1)^2>0.
\end{equation*}
This observation allows us to refine the physical picture proposed in Ref.~\cite{harada_kawashima2019}. Sufficiently close to $p_c$ in the active phase, the contributions of empty and nonempty configurations to the collision probability have the \emph{same} exponential dependence on the interval size. What distinguishes this regime is that, even for nonempty configurations contributing appreciably to collisions, activity is confined to the two ends of the interval.

For $r=2n$, $B$ contains $n-1$ even and $n$ odd sites. Thus $P(B=0)=(E_{n-1}+E_n)/2$. If the even sublattice survives in both snapshots, they agree in $B$ with probability $C_{n-1}$. Similarly, for the odd sublattice we obtain $C_n$, while for different sublattices we obtain $E_{n-1}E_n$ since $B$ must be empty in both. These three possibilities have probabilities $1/4$, $1/4$ and $1/2$, respectively. Counting the even and odd sites in $AB$, $BC$ and $ABC$ similarly gives
\begin{align}
 P_2(B)&=\frac{C_{n-1}+C_n+2E_{n-1}E_n}{4},\nonumber\\
 P_2(AB)=P_2(BC)&=\frac{C_n+E_n^2}{2},\nonumber\\
 P_2(ABC)&=\frac{C_n+C_{n+1}+2E_nE_{n+1}}{4}.
 \label{eq:dp-parity-collisions}
\end{align}
Using $C_n\simeq E_n^2/f$ and $E_{n-1}\simeq e^\sigma E_n$, we obtain
\begin{equation*}
 \frac{P(B{=}0)^2}{P_2(B)}
 =\frac{(E_{n-1}+E_n)^2}{C_{n-1}+C_n+2E_{n-1}E_n}
 \to\frac{f(\cosh\sigma+1)}{\cosh\sigma+f}.
\end{equation*}
Since $f>0$ and $\sigma>0$, Eq.~\eqref{eq:dp-witness-active} gives a strictly positive limit for both the witness and the defect. We expect $f$ to remain positive throughout $p_c^{(2)}<p<p_c$.

Finally, let us bound the energy cost of activating a single site $i$ in an otherwise empty interval on the surviving sublattice. For any $0<p<p_c$, we can set $t=1$ in Eq.~\eqref{eq:dp-single-site}. Since activity dies out in one step only if both neighbors of $i$ are closed, $q_1=p^2$. Thus, if $i$ is at least $\ell$ sites from either end of the interval,
\begin{equation}
 \Delta E_i=-\log\frac{P_n(\{i\})}{E_n}
 =-\log R_n(\{i\})\geq \log\ell+3\log p.
 \label{eq:dp-insertion-energy}
\end{equation}
For uniformly absolutely summable interactions, the energy cost of flipping a single spin would be bounded irrespective of the configuration of the remaining spins. Equation~\eqref{eq:dp-insertion-energy} thus rules out such interactions throughout the active phase, even on the surviving sublattice. A similar argument was used in Ref.~\cite{liggett_steif2006} for the continuous-time contact process in 1d.
\par
\endgroup

\subsection{\textcolor{DPrevision}{Large-distance limits in the active phase}}
\label{app:dp-active}

\newtheorem{corollary}{Corollary}

\begingroup
\color{DPrevision}
\begin{corollary}\label{cor:dp-active}
Let us consider two even sites on the infinite chain, with either sublattice equally likely to survive. In the active phase sufficiently close to $p_c$,
\begin{align}
 \lim_{r\to\infty} I_{\mathrm{witness}}
 &=\lim_{r\to\infty}\tilde I_{\mathrm{defect}}
 =\frac{f(\cosh\sigma-1)}{e^\sigma(\cosh\sigma+f)},\nonumber\\
 I_2^\infty(p)&=2\log\frac{\cosh\sigma+f}{1+f}.
 \label{eq:dp-empty-i2}
\end{align}
Here $f=\lim_{n\to\infty}E_n^2/C_n$ is the fraction of collisions in which a long interval on the surviving sublattice is empty, and $e^{-\sigma}=\lim_{n\to\infty}E_{n+1}/E_n$. As $p\uparrow p_c$, the large-distance values of the witness and defect are both $\simeq\sigma^2/4$, half the corresponding value of $I_2$.
\end{corollary}

\noindent\emph{Proof.} By Theorem~\ref{thm:dp-ends}, we need only the contribution of an empty $B$ to the witness and defect. Substituting the above limit of $P(B{=}0)^2/P_2(B)$ in Eq.~\eqref{eq:dp-witness-active} gives their common value. To calculate $I_2$, we use $C_n\simeq E_n^2/f$ and $E_{n\pm1}\simeq E_ne^{\mp\sigma}$ in Eq.~\eqref{eq:dp-parity-collisions}, giving
\begin{align*}
 \frac{P_2(B)}{P_2(AB)}&\to e^\sigma\frac{\cosh\sigma+f}{1+f},\\
 \frac{P_2(ABC)}{P_2(BC)}&\to e^{-\sigma}\frac{\cosh\sigma+f}{1+f}.
\end{align*}
Multiplying the two ratios and taking the logarithm gives Eq.~\eqref{eq:dp-empty-i2}. As $p$ approaches $p_c$ from below, $f\to1$ by Theorem~\ref{thm:dp-dominance} and $\sigma\to0$ since $e^{-\sigma}\geq E_1=1-\rho$. The factor of two then follows by expanding $\cosh\sigma\simeq1+\sigma^2/2$. Assuming $\sigma\sim1/\xi_\perp$~\cite{harada_kawashima2019}, we thus expect all three quantities to vanish as $\xi_\perp^{-2}$.
\par
\endgroup

{\color{DPcollision}
For odd separations between $A$ and $C$, the relation between the two measures and the fraction of empty collisions is particularly simple. Let $r=2n+1$, so that $A$ and $C$ belong to opposite sublattices. Even one active site in $B$ then tells us which of $A$ and $C$ is necessarily inactive. Thus only an empty $B$ contributes to the numerators of both measures. Since $B$ contains $n$ sites of each sublattice, $P(B=0)=E_n$ and, given that $B$ is empty, either sublattice is equally likely to survive. On the surviving sublattice, the next site is active with probability $1-E_{n+1}/E_n$. Thus $P(a=1\mid B=0)=P(c=1\mid B=0)=(1-E_{n+1}/E_n)/2$. Now $A$ and $C$ can never be simultaneously active, so we obtain
\begin{equation*}
 I_{\mathrm{witness}}=-\tilde I_{\mathrm{defect}}
 =-\frac{P(B=0)^2}{P_2(B)}\frac{(1-E_{n+1}/E_n)^2}{4}.
\end{equation*}
Here $P_2(B)=(C_n+E_n^2)/2$, since the probability of agreement is $C_n$ if the same sublattice survives in both snapshots and $E_n^2$ otherwise. Thus $P(B=0)^2/P_2(B)\to 2f/(1+f)$. Since $E_{n+1}/E_n\to e^{-\sigma}<1$ throughout the active phase (Lemma~\ref{lem:dp-empty}), both measures approach nonzero constants if and only if $f>0$. In contrast, the weight of this same configuration in CMI is simply $P(B=0)=E_n$. Since all other configurations give zero, we obtain
\begin{equation*}
 I(A:C\mid B)=E_n I(A:C\mid B=0)\leq E_n\log 2.
\end{equation*}
Thus for odd separations CMI decays exponentially throughout the active phase.
\par}

\subsection{\textcolor{DPrevision}{Conditional correlations at criticality}}
\label{app:dp-critical}

\begingroup
\color{DPrevision}
At $p_c$ we return to the QS distribution on a ring, since in the steady state on the infinite chain there would be no activity. Recall that \textcolor{DPcollision}{for $r = 2n$} at fixed $r/\textcolor{DPcollision}{L_x}$ we expect an empty $B$ to contribute to the witness an amount of order $1/r^2$ (Sec.~\ref{sec:dp1}). To show that this gives the leading behavior of both the witness and the defect, we now need the sum in Eq.~\eqref{eq:dp-nonempty-defect} to vanish \emph{faster} than $1/r^2$.

Let us rewrite each term in the numerator as
\begin{align*}
 &\big|P(1,b,1)P(b)-P(1,b)P(b,1)\big|\\
 &=\big|P(1,b,1)P(-1,b,-1)-P(1,b,-1)P(-1,b,1)\big|\\
 &\leq\tfrac12\Pr(b_1=b_2=b,\,a_1\ne a_2,\,c_1\ne c_2).
\end{align*}
Indeed, adding the two products and counting both orderings of the snapshots gives precisely the probability of agreeing on $b$ and disagreeing at both $A$ and $C$. Since $P_2(B)\geq P(B=0)^2$ stays bounded away from zero, we need only show that the probability of such pairs with a nonempty $B$ is $o(r^{-2})$.

To calculate this probability, let us first count all pairs that agree in $B$ and disagree at both $A$ and $C$, and then subtract those for which $B$ is empty. From pairs that agree in $B$ we subtract those that also agree at $A$ or $C$, adding back those that agree at both since we subtracted them twice. Let $H_n=C_n-E_n^2$ denote the probability of a nonempty collision on $n$ sites of the surviving sublattice. Using Eq.~\eqref{eq:dp-parity-collisions}, we obtain
\begin{align*}
 &P_2(B)-2P_2(AB)+P_2(ABC)\\
 &=P(B{=}0)^2-2P(AB{=}0)^2+P(ABC{=}0)^2\\
 &\quad+\tfrac14(H_{n-1}-2H_n+H_{n+1}).
\end{align*}
For a nonempty collision, any one active site we pick in the first snapshot must be active in the second. Thus $H_n\leq(1-E_n)\rho\to0$. As in Sec.~\ref{sec:dp1}, we assume that $E_n$ approaches a smooth, nonzero function $F(2n/\textcolor{DPcollision}{L_x})$. We further assume that $H_n$ vanishes smoothly, i.e., its first two derivatives with respect to $2n/\textcolor{DPcollision}{L_x}$ vanish as well. Thus the second difference $H_{n-1}-2H_n+H_{n+1}$ is $o(r^{-2})$.

The combination $P(B{=}0)^2-2P(AB{=}0)^2+P(ABC{=}0)^2$ counts pairs with $B$ empty in both snapshots and each of $A$ and $C$ active in at least one. This includes extra pairs in which, say, $A$ is active in \emph{both} snapshots. In such a pair, one snapshot has both $A$ and $C$ active and the other has at least one active. Since
\begin{align*}
 P(a{=}1,B{=}0)&=P(B{=}0)-P(AB{=}0)=O(r^{-1}),\\
 P(a{=}c{=}1,B{=}0)&=P(B{=}0)-2P(AB{=}0)\\
 &\quad+P(ABC{=}0)=O(r^{-2}),
\end{align*}
by the expansion of $F$ in Sec.~\ref{sec:dp1}, multiplying the two probabilities gives only $O(r^{-3})$ for these extra pairs. Thus all nonempty configurations together contribute $o(r^{-2})$ to both measures.

\begin{figure*}[t]
	\centering
	\includegraphics[width=\textwidth]{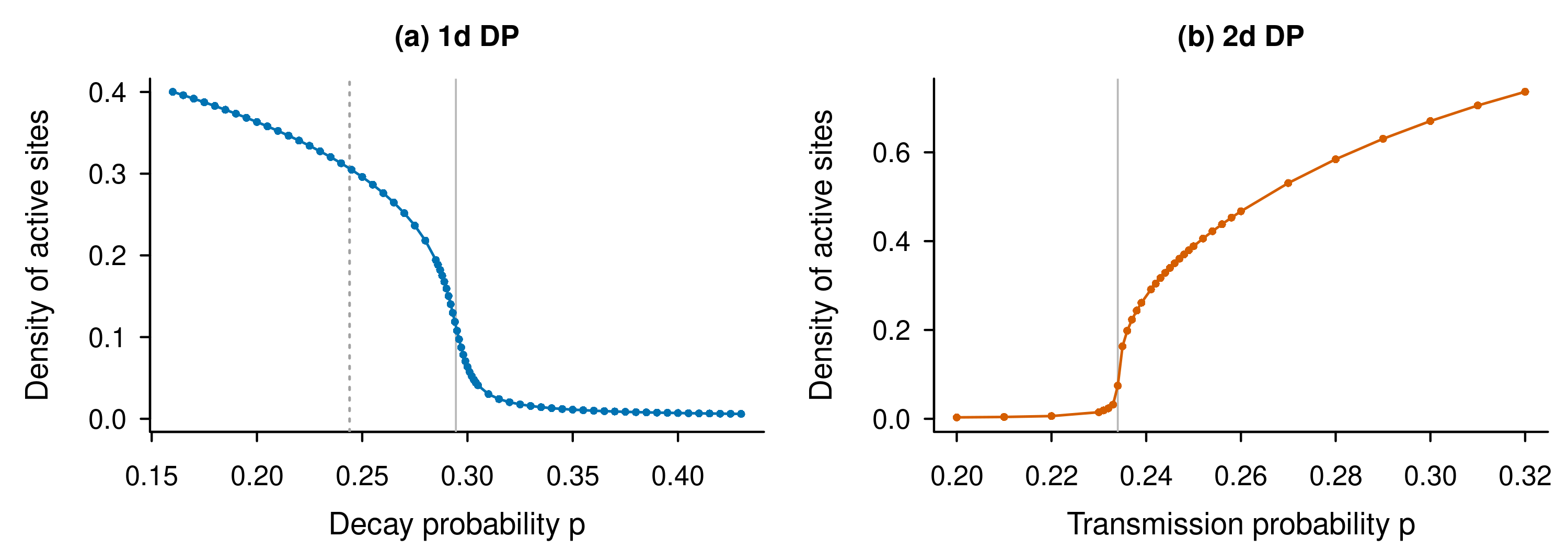}
	\caption{Density of active sites in the QS state for (a) 1d DP on a ring of $\textcolor{DPcollision}{L_x}=384$ sites and (b) 2d DP on a $1024\times 6$ ladder. In (a) we average over both sublattices. The vertical lines are the same as in Figs.~\ref{fig:dp1} and~\ref{fig:dp}. Error bars denote one standard error and are smaller than the symbols.}
	\label{fig:dp-activity}
\end{figure*}

\begin{table*}[t]
	\caption{System sizes and approximate number of observations $N$ at each value of the tuning parameter and $r$. For 2d DP we show the data up to $p=0.32$ in Fig.~\ref{fig:dp}.}
	\label{tab:simulation-parameters}
	\begin{ruledtabular}
		\begin{tabular}{llll}
			Model & System size & Parameter range & $N$\\
			\hline
			2d Ising & $1024\times6$ & $T=1.80$--$6.00$ & $5\times10^8$ ($T\leq3.0$), $2\times10^9$ ($T\geq3.2$)\\
			1d DP & $\textcolor{DPcollision}{L_x}=16r$, $r=4,8,\ldots,32$ & $p=0.160$--$0.430$ & $2\times10^7$\\
			2d DP & $1024\times6$ & $p=0.200$--$0.400$ & $10^7$--$6\times10^9$\\
			2d Toom & $1024\times6$ & $T=0.100$--$0.300$ & $5\times10^8$ ($T<0.20$), $1.65\times10^{10}$ ($T\geq0.20$)
		\end{tabular}
	\end{ruledtabular}
\end{table*}

Interestingly, the same calculation also gives $I_2$. Let us expand the two logarithms in
\begin{equation*}
 I_2=\log\frac{P_2(B)}{P_2(AB)}+\log\frac{P_2(ABC)}{P_2(AB)}
\end{equation*}
about unit arguments. The linear terms add up to $[P_2(B)-2P_2(AB)+P_2(ABC)]/P_2(AB)$, precisely the combination we just calculated divided by $P_2(AB)$. In the quadratic terms we need $P_2(B)-P_2(AB)$ and $P_2(ABC)-P_2(AB)$ only to order $1/r$. By Eq.~\eqref{eq:dp-parity-collisions} the nonempty intervals contribute $(H_{n\mp1}-H_n)/4=o(1/r)$ to these differences. We can therefore keep only empty intervals in $I_2$. Expanding the logarithm and using $P(AB{=}0)^2/P_2(B)\to1$ gives, to order $1/r^2$,
\begin{align}
 I_2&\simeq 2\log\frac{P(B{=}0)P(ABC{=}0)}{P(AB{=}0)^2}\nonumber\\
 &\simeq 2\,\frac{P(B{=}0)P(ABC{=}0)-P(AB{=}0)^2}{P_2(B)}.
 \label{eq:dp-i2-critical-distance}
\end{align}
Comparing with Eq.~\eqref{eq:dp-witness-intervals}, we thus expect $I_2=2I_{\mathrm{witness}}$ and $\tilde I_{\mathrm{defect}}=|I_{\mathrm{witness}}|$ to leading order.
\par
\endgroup

\section{Details of the Monte Carlo simulations}
\label{app:numerics}

Here we describe how we sampled the steady states, estimated the error bars in Figs.~\ref{fig:glauber}--\ref{fig:toom} and obtained the scaling collapses in Figs.~\ref{fig:dp1} and~\ref{fig:dp1-collision}.

\emph{Generating snapshots.} In simulating DP on a finite system, we would like to sample the quasistationary (QS) distribution even though a run eventually reaches the absorbing state. To this end we save a list of 1000 configurations in which at least one site is active. Once the list is full, with probability $0.01$ per update we replace a randomly chosen entry by the current active configuration. Whenever the activity dies out, we resume the dynamics from a configuration chosen at random from this list.

In one dimension we start with activity confined to one sublattice, as appropriate for the QS distribution discussed in Sec.~\ref{sec:dp1}. We start half the runs with every site of this sublattice active and the other half with a single active site. We discard the first $2\times10^6$ updates and record a snapshot every 40 updates thereafter. We checked that the two initial conditions give consistent results. As a further check, for small systems ($\textcolor{DPcollision}{L_x}=8,12$) we found good agreement between the sampled QS distribution and the one obtained directly from the transition matrix.

For 2d DP and Toom's automaton we discard the first $10^5$ updates and record a snapshot every ten updates. For Toom's automaton we start with all spins up. For the Ising model we first perform $10^5$ heat-bath sweeps. Since we are interested in the Gibbs distribution, we can also use cluster updates to reduce correlations between successive snapshots. We perform 40 heat-bath sweeps and eight Swendsen--Wang sweeps~\cite{swendsen_wang1987} between snapshots.

\emph{Counting collisions and estimating errors.} Since we need only the spins in $ABC$ to calculate our conditional correlators, we can obtain several observations of $(a,b,c)$ from a single snapshot of the entire system. In one dimension we choose the position of $ABC$ uniformly at random on the ring, giving one observation per snapshot. On the cylinder we place $ABC$ at 32 nonoverlapping positions, each at least $L_x/8$ from the open ends. Thus a single snapshot gives us 32 observations for each of the six strip widths. Table~\ref{tab:simulation-parameters} lists the total number of observations at each value of the tuning parameter.

We first add the counts $n_b,n_{A,b},n_{C,b},n_{AC,b}$ from all runs at a given parameter and geometry and then calculate the witness and defect. Averaging the results of the individual runs would miss all collisions between configurations obtained in different runs. Observations from the same snapshot, or from successive snapshots of the same run, can be correlated. To account for this in the error bars, we divide the runs into 96 independent groups, keeping all observations from any one run together. We omit each group in turn, recompute the observables from the remaining counts and use the variation among these 96 estimates to obtain the jackknife error bars.

\emph{Scaling collapse.} Close to the absorbing transition in 1d DP, we expect our various conditional correlators to scale as $r^{-\alpha}f((p-p_c)r^{1/\nu})$ at fixed $r/\textcolor{DPcollision}{L_x}$. To obtain the scaling collapse shown in the insets of Fig.~\ref{fig:dp1}, we set $r/\textcolor{DPcollision}{L_x}=1/16$ and fit $\alpha$, $\nu$ and the scaling function $f$ simultaneously for each panel. We approximate $f$ by a cubic spline with 13 coefficients and weight each data point by its inverse variance. Fixing $p_c=0.295$ and using $0.285\leq p\leq0.305$ and $r\geq16$ gives $(\alpha,\nu)=(2.13,0.94)$, $(2.15,0.96)$, $(2.14,0.95)$ and $(2.39,1.28)$ for panels (a)--(d), respectively. Including smaller sizes or extending the fit to $0.265\leq p\leq0.325$ worsens the collapse. Even in the range shown, fitting $p_c$ changes $\alpha$ from about $2.1$ to $1.9$ in panels (a)--(c). Thus the data are consistent with an inverse-square decay, but the fits are sensitive to the choice of $p_c$.

For the collision transition in Fig.~\ref{fig:dp1-collision}, we replace $p_c$ by $p_c^{(2)}$ and approximate $\log f$ by a cubic polynomial. We use $0.235\leq p\leq0.255$ and $12\leq r\leq32$.

\bibliography{references,resetting}

\end{document}